\documentclass[11pt,a4paper]{article}
\usepackage[margin=27mm,top=25mm,bottom=27mm]{geometry}
\usepackage{amsmath,amssymb,amsthm,booktabs,enumitem}
\usepackage{tikz}
\usetikzlibrary{arrows.meta}
\usepackage[font=small,labelfont=bf,labelsep=period]{caption}
\DeclareCaptionType{algorithm}
\newcounter{algline}
\usepackage{hyperref}
\definecolor{teal}{HTML}{185365}
\definecolor{clay}{HTML}{97381D}
\definecolor{slate}{HTML}{45586A}
\hypersetup{colorlinks=true,linkcolor=teal,citecolor=teal,urlcolor=teal,
 pdftitle={A polynomial speedup for Word Break},pdfauthor={Shunsuke Inenaga},
 bookmarksnumbered}
\newtheorem{theorem}{Theorem}
\newtheorem{lemma}[theorem]{Lemma}
\newtheorem{corollary}[theorem]{Corollary}
\newtheorem{fact}[theorem]{Fact}
\newcommand{\ints}[2]{[#1\mathinner{..}#2]}

\newcommand{\txt}[2]{S(#1,#2]}
\newcommand{\ceil}[1]{\lceil #1\rceil}
\newcommand{\ind}[1]{[\,#1\,]}
\newcommand{\str}[1]{\mathtt{#1}}
\newcommand{\eps}{\varepsilon}
\newcommand{\soft}{\widetilde O}
\newcommand{\rev}[1]{{#1}^{\rm R}}
\newcommand{\Report}{\text{\normalfont\scshape Report}}

\newcommand{\per}{\operatorname{per}}

\setlist{topsep=4pt,itemsep=3pt,parsep=0pt,leftmargin=2em}
\title{A polynomial speedup for Word Break}
\author{Shunsuke Inenaga\\[.15em]
 {\small Department of Informatics, Kyushu University}}
\date{}
\begin{document}
\makeatletter
{\centering
  {\LARGE\@title\par}
  \vspace{.85em}
  {\large\begin{tabular}{@{}c@{}}\@author\end{tabular}\par}
}
\makeatother
\begingroup
\setlength{\leftmargini}{0em}
\begin{abstract}
\noindent Given a string $S$ of length $n$ and a dictionary $D$ of total
length $M$, the Word Break problem is to determine whether $S$
belongs to $D^*$, i.e., is a concatenation of words in $D$.
Bringmann, Gr{\o}nlund, and Larsen [FOCS 2017] gave a deterministic
$O(M+n(M\log M)^{1/3})$-time algorithm for this problem.
Their algorithm uses Boolean convolution, which can be computed
using the fast Fourier transform (FFT).\looseness=-1

For integer alphabets, we give a simple deterministic
$O(M+nM^{1/3})$-time algorithm. Bit packing and table lookups
further reduce the time to $O(M+nM^{1/3}/\log^{2/3} M)$. Neither
algorithm uses matrix multiplication or the FFT.

In addition, we show that the exponent $1/3$ itself can be improved.
Our main result is a deterministic $O(M+nM^{1/3-\eps})$-time
algorithm for some constant $\eps>0$. Within this time bound, we find
all prefixes of $S$ that belong to $D^*$ and compute a decomposition
of $S$ if $S\in D^*$. We use fast matrix multiplication
to batch Boolean vector--matrix products with partially known inputs.
The key to bounding the cost of corrections is the monotonicity of
membership in $D^*$ along suitably chosen chains of prefixes of $S$.
\end{abstract}
\endgroup

\section{Introduction}\label{sec:intro}
\begingroup
\linespread{0.97}\selectfont

Let $D$ be a finite set of nonempty strings, called a \emph{dictionary},
and let $D^*$ denote the set of concatenations of zero or more words
in $D$. The \emph{Word Break} problem is to determine whether a
given string $S$ belongs to $D^*$. For instance, for
$D=\{\str{a},\str{ab},\str{bc}\}$, we have
$\str{abc}=\str{a}\cdot\str{bc}\in D^*$. Choosing the longest prefix
$\str{ab}$ in $D$ would leave $\str{c}$, which does not belong to $D^*$.

Let $n$ be the length of $S$ and let $M=\sum_{w\in D}|w|$.
For $0\le j\le n$, let $P[j]=1$ if the prefix of $S$ of length $j$
belongs to $D^*$, and let $P[j]=0$ otherwise. Then $P[0]=1$, and
for $j>0$ we have $P[j]=1$ iff some word of length $d$ in $D$
ends at position $j$ in $S$ and $P[j-d]=1$. Since there are
$O(\sqrt M)$ distinct word lengths in $D$, reporting all occurrences
by the Aho--Corasick algorithm~\cite{AC} gives an $O(M+n\sqrt M)$-time
algorithm over a constant-size alphabet.

Word Break is a special case of regular expression membership testing.
For $D=\{w_1,\ldots,w_k\}$ the corresponding regular expression is
$(w_1\mid\cdots\mid w_k)^*$. In their study of regular expression
matching, Backurs and Indyk~\cite{BI} gave a randomized
$\soft(nM^{4/9}+M)$-time algorithm for Word Break, where $\soft$
suppresses polylogarithmic factors.

Bringmann, Gr{\o}nlund, and Larsen~\cite{BGL} improved this bound to
$O(M+n(M\log M)^{1/3})$ deterministically. Their algorithm uses
Boolean convolution, which they reduce to fast integer multiplication.
Bernardini et al.~\cite{BGPPR} pointed out that the use of the fast
Fourier transform (FFT) makes it unclear whether this algorithm
should be considered combinatorial.

Bringmann et al.~\cite{BGL} also showed that,
under the combinatorial $k$-Clique conjecture, no combinatorial algorithm
solves Word Break in $O(M+nM^{1/3-\eps})$ time for any constant $\eps>0$.

Bringmann, Gr{\o}nlund, K{\"u}nnemann, and Larsen~\cite{BGKL}
subsequently obtained the same conditional lower bound without
the restriction to combinatorial algorithms, under the NFA
Acceptance Hypothesis. The NFA acceptance problem asks whether
a given nondeterministic finite automaton (NFA) accepts a given string.
Recently, Jin~\cite[Theorem~1.1]{Jin} refuted the NFA Acceptance
Hypothesis with a randomized algorithm. The reduction
in~\cite[proof of Theorem~4.1]{BGKL} is from a graph formulation of
NFA acceptance to Word Break, so Jin's result does not directly yield
a polynomial speedup for Word Break. Jin~\cite[p.~3]{Jin} suggested
such a speedup as a natural next step.

\medskip\noindent\textbf{Our results.}\enspace%
In this paper, we obtain a polynomial speedup for Word Break.
We first give a deterministic \emph{combinatorial}
$O(M+nM^{1/3})$-time algorithm for integer alphabets
(Section~\ref{sec:simple}). Bit packing and table lookups further
reduce the running time to
$O(M+nM^{1/3}/\log^{2/3} M)$ (Appendix~\ref{app:log}).
Neither algorithm uses matrix multiplication or the FFT.

By combining a subroutine of the algorithm in Section~\ref{sec:simple}
with fast matrix multiplication, we improve the exponent $1/3$ itself.
This gives our main result.

\begin{theorem}\label{thm:main}
Let $S$ be a string of length $n$ and $D$ a dictionary of total
length $M\ge 1$ over an integer alphabet. For some constant
$\eps>0$, there is a deterministic algorithm that determines which
prefixes of $S$ belong to $D^*$ in $O(M+nM^{1/3-\eps})$ time. If $S\in D^*$, we
can also compute a decomposition of $S$ into words in $D$ within
the same time bound.
\end{theorem}

We may take $\eps=1/10\,000$ (Section~\ref{sec:finish}). For $M=\Theta(n)$,
the running time is $O(n^{4/3-\eps})$. We assume the word RAM with word size
$\Theta(\log(n+M))$ bits. Each character fits in one word, and $S$ and $D$
are given explicitly.

We represent occurrences by Boolean matrices in order to compute several
vector--matrix products at once. However, an input bit of one product
may depend on the output of another. We find chains of prefixes along
which membership in $D^*$ is nondecreasing. This allows us to use earlier
bits on a chain in place of unknown bits and to bound the number of corrections.

As noted in~\cite{BGL}, there is no generally accepted definition of a
combinatorial algorithm. Our main algorithm uses fast matrix multiplication
and is thus non-combinatorial in the sense of~\cite{BGL}. Since our other
algorithms retain the exponent $1/3$, none of our results refutes the
combinatorial $k$-Clique conjecture.\footnote{%
Vassilevska Williams and Zamir~\cite{VWZ} recently refuted the general
$k$-Clique hypothesis. Their algorithm solves $9$-Clique on $N$-vertex graphs
in $O(N^{9-\delta})$ time for some constant $\delta>0$ even with naive matrix
multiplication. As observed by Nogami et al.~\cite[Remark~7]{NNT}, this would
also refute the combinatorial $k$-Clique conjecture if this variant of their
algorithm were considered combinatorial.}

As a consequence of Theorem~\ref{thm:main}, we can compute the reachable states
of an $h$-state NFA after each prefix of a length-$\ell$ input deterministically
in $O(h^3+\ell h^{2-3\eps})$ total time. Here we assume a constant-size
alphabet, one initial state, and no transitions on the empty string.

\medskip\noindent\textbf{Organization of this paper.}\enspace%
Section~\ref{sec:pre} gives the preliminaries. In Section~\ref{sec:simple}
we present the combinatorial ${O(M+nM^{1/3})}$-time algorithm.
In Section~\ref{sec:interval} we show how to reuse part of this
algorithm and outline our approach to a polynomial speedup.
In Sections~\ref{sec:matrices}--\ref{sec:answers} we represent occurrences
by matrices, find chains of prefixes, and use the chains to batch products.
Sections~\ref{sec:nfa} and~\ref{sec:conclusion} give the NFA
application and concluding remarks. Appendices~\ref{app:strings}--\ref{app:jump}
describe the preprocessing, the logarithmic improvement, and an alternative
$O(M+nM^{1/3})$-time algorithm using the jump queries of Bringmann et al.~\cite{BGL}.

\section{Preliminaries}\label{sec:pre}

\paragraph{Strings.}
Let $\Sigma$ be an integer alphabet. For any string $w$ over $\Sigma$,
let $|w|$ and $\rev{w}$ denote its length and reversal, respectively.
We denote by $w[i]$ the $i$th character of $w$ for $1\le i\le |w|$.
We number the \emph{boundaries} of $w$ from 0 to $|w|$, where
boundary $i$ immediately follows the prefix of length $i$.
For $0\le i<j\le |w|$, let $w(i,j]=w[i+1]\cdots w[j]$.
Let $w(i,i]$ be the empty string $\epsilon$. For any integer $k\ge0$,
$w^k$ denotes the concatenation of $k$ copies of $w$.
In particular, $w^0=\epsilon$.
An occurrence of $w$ in $S$ is a pair $(i,j)$ such that $\txt{i}{j}=w$.
We call $i$ and $j$ its starting and ending boundaries, respectively.
We draw an edge $i\to j$ whenever $\txt{i}{j}\in D$.
Thus $P[j]=1$ iff boundary $j$ is reachable from boundary 0.

An integer $p$ with $1\le p\le |w|$ is a period of $w$ if
$w[i]=w[i+p]$ for all $1\le i\le |w|-p$. We denote by $\per(w)$
the smallest period of a nonempty string $w$. A nonempty string is
\emph{primitive} if it is not a power of a shorter string.
A rotation of $w=uv$ is the string $vu$.
If $p=\per(w)$, then $w(0,p]$ is primitive. We use the following
simple observation several times.

\begin{lemma}\label{lem:period}
Let $p=\per(w)$. Any substring of $w$ of length at least $2p$ has
smallest period $p$.
\end{lemma}
\begin{proof}
If such a substring has a period $q<p$, then for $p$ consecutive
positions its characters agree with those $q$ positions to their
right. These positions represent all residues modulo $p$. Hence the
infinite repetition of $w(0,p]$ has period $q$, a contradiction.
\end{proof}

\par\endgroup
\begingroup
\linespread{0.97}\selectfont
\paragraph{Tries.}
We identify each trie node with the string it spells. Its depth is
the length of this string, and it is terminal if it spells a word
in the collection. For every text
suffix we find the deepest trie node spelling a prefix of this
suffix. Its terminal ancestors, including the node itself if
terminal, give all matching words in decreasing order of length,
in constant time per word after preprocessing. Reversing the words
and the text gives the analogous queries for words ending at each
boundary. Appendix~\ref{app:strings} describes the preprocessing.

For each internal node of a rooted tree we select an edge to a child
with the largest subtree, breaking ties arbitrarily. The selected edges
partition the vertices into paths, possibly consisting of one node.
Every root-to-node path in a tree of size $m$ meets $O(\log m)$
such paths, since each unselected edge at least halves the subtree
size. This is the heavy path decomposition~\cite{ST}. We store each
path as an array and record its top node at every node on the path.

\paragraph{Notation and computation model.}
All logarithms are to base two unless otherwise specified.
For integers $a,b$, let $\ints{a}{b}=\{i\in\mathbb{Z}\mid a\le i\le b\}$.
Thus $\ints{a}{b}=\emptyset$ if $a>b$.
For $p>0$, $a\bmod p$ is the least nonnegative
residue of $a$ modulo $p$. For a condition $E$, $\ind{E}$ is 1 if $E$ holds and 0
otherwise. The notation $\soft(\cdot)$ suppresses polylogarithmic
factors. Throughout the proof of Theorem~\ref{thm:main} these are
polynomials in $\log M$ only. In particular, a bound of
$O(M)+\soft(f(n,M))$ has a term linear in $M$.
We assume that $M$ is sufficiently large. For bounded $M$, direct
comparison with the dictionary takes $O(n+1)$ time. The empty text
is dealt with separately.

\par\endgroup
\setlength{\abovedisplayskip}{8pt plus 2pt minus 4pt}
\setlength{\belowdisplayskip}{8pt plus 2pt minus 4pt}
\setlength{\intextsep}{9pt plus 2pt minus 2pt}
\section{A simple \texorpdfstring{$O(M+nM^{1/3})$}{O(M + nM\textasciicircum(1/3))}-time algorithm}\label{sec:simple}

\begingroup
\linespread{0.97}\selectfont
\setlength{\abovedisplayskip}{5pt plus 2pt minus 2pt}
\setlength{\belowdisplayskip}{5pt plus 2pt minus 2pt}
Suppose that boundaries 4 and 8 are reachable. A word of length 36
starting at 4 and one of length 32 starting at 8 both make 40
reachable. We need only the distinct ending
boundaries, even when many occurrences lead to each of them.

For each power of two $x\le\min(n,M)$, let $D_x=\{w\in D\mid
x\le |w|<2x\}$. We call $D_x$ a \emph{length class}. Throughout,
$x$ ranges over these powers of two with $D_x\ne\emptyset$.
For each $x$ we partition $0,\ldots,n$ into blocks of
$h_x=\max\{1,x/2\}$ boundaries, possibly fewer in the last block.
Let $z$ and $d=\min\{n,z+h_x-1\}$ be the first and last boundaries
of a block. Given $P[z],\ldots,P[d]$, we compute
\[
 \Report(x,z)=
 \{j\in\ints{z+x}{n}\mid \exists\,i\in\ints{z}{d}\text{ such that }P[i]=1
                   \text{ and }\txt{i}{j}\in D_x\}.
\]
The block size serves two purposes. First, every reported end lies beyond the block,
\begin{equation}\label{eq:ends}
             d<z+x\le j\le d+2x-1
             \qquad\text{for every }j\in\Report(x,z).
\end{equation}
Thus we can wait until all bits in the block are known.
Second, for $x\ge2$ all occurrences contain a common substring of length $x/2$.
We use this overlap to prove Lemma~\ref{lem:block} in Section~\ref{sec:block}.

\begin{lemma}\label{lem:block}
After $O(M+n\log M)$-time preprocessing for all classes,
we can compute $\Report(x,z)$ in $O(C(x))$ time deterministically
without matrix multiplication or the FFT, where
\[
                   C(x)=\min\{x^2,M^{2/5}x^{4/5}\}.
\]
\end{lemma}

\paragraph{Computing the prefix membership bits.}
Initially only 0 is marked. For $j=0,\ldots,n$, let $P[j]=1$ iff
$j$ is marked. We then call $\Report(x,z)$ for all blocks ending at
$j$ and mark the returned boundaries. By~\eqref{eq:ends}, the starting
block of every edge into $j$ was processed before $j$. Hence by
induction each $j>0$ is marked iff some edge $i\to j$ has $P[i]=1$.

Let $Q$ be the largest power of two at most $M^{1/3}$. Summing over
$O(n/x)$ blocks per class and then over powers of two gives a total time of
\[
 O\left(M+n\log M+n\sum_{x\le Q}x
             +n\sum_{x>Q}\frac{M^{2/5}}{x^{1/5}}\right)
 =O(M+nM^{1/3}).
\]

\paragraph{Recovering a decomposition.}
If $P[n]=1$, we start at $j=n$ and enumerate matches ending at $j$
in increasing order of length (Appendix~\ref{app:strings}). We take
the first length $d$ with $P[j-d]=1$ and continue at $j-d$ until
we reach 0. We examine at most $d$ lengths per step, and the chosen
lengths sum to $n$. This takes $O(M+n\log M)$ time including preprocessing.
\begin{theorem}\label{thm:simple}
Over integer alphabets, we can compute all prefix membership bits
and, if $S\in D^*$, a decomposition of $S$ deterministically in
$O(M+nM^{1/3})$ time without matrix multiplication or the FFT.
\end{theorem}

This bound holds even if each bit of $P$ occupies a separate word.
In Appendix~\ref{app:log} we improve it by bit packing and table lookups.
\par\endgroup

\begingroup
\linespread{0.97}\selectfont
\setlength{\abovedisplayskip}{6pt plus 2pt minus 2pt}
\setlength{\belowdisplayskip}{6pt plus 2pt minus 2pt}
\setlength{\intextsep}{8pt plus 1pt minus 2pt}
\subsection{Processing a block of starting boundaries}\label{sec:block}

We now implement $\Report(x,z)$ from Lemma~\ref{lem:block}. The two
terms in $C(x)$ agree at $x^3=M$. For $x^3\le M$ we can afford to
list all occurrences. For larger $x$ we exploit their overlap.

If $z+x>n$, we return the empty set. Otherwise we mark ends in a
Boolean array of size $O(x)$ by~\eqref{eq:ends}. Initializing and
reading it take $O(x)$ time. For $x^3\le M$ we use the trie of
$D_x$ to enumerate matches from reachable starts. Each start gives
at most $x$ matches, one per length, so this takes $O(x^2)$ time.

\paragraph{The common substring.}
Let $x^3>M$ and $k=|D_x|$. Two occurrences of the same word
starting in the block overlap, so the distance between their starts
is a period. Hence each word of smallest period greater than $x/16$
occurs $O(1)$ times in the block. A trie for these words gives all
their occurrences from reachable starts in $O(x+k)$ time.

For the remaining words, we exploit the fact that all starts precede
$z+x/2$ and all ends are at least $z+x$. Thus every occurrence
contains $V=\txt{z+x/2}{z+x}$. For example, let
$S=(\str{ab})^{32}$ and
$D=\{\str{a},(\str{ab})^{16},(\str{ab})^{16}\str{a},(\str{ba})^{17}\}$.
Only 0 and 1 are reachable in the first block for $x=32$, giving
$\Report(32,0)=\{32,33,35\}$ (Fig.~\ref{fig:common}).
\begin{figure}[htb]
\centering
\begin{tikzpicture}[x=.336cm,y=.47cm,>=Stealth,font=\small]
\fill[teal!11] (16,-3.34) rectangle (32,.04);
\draw[slate!75] (0,0)--(35,0);
\foreach \i in {0,...,35}{\draw[slate!70] (\i,-.09)--(\i,.09);}
\foreach \i/\dx in {0/-.18,1/.18,15/-.38,16/.38,32/-.43,33/.29,35/.08}{
\draw[slate!80] (\i,.09)--(\i+\dx,.32);
\node[above,inner sep=0pt,font=\scriptsize] at (\i+\dx,.4) {$\i$};}
\foreach \i in {0,1,32,33,35}{\draw[dashed,slate!45] (\i,0)--(\i,-3.16);}
\foreach \i in {16,32}{\draw[teal!70] (\i,0)--(\i,-3.3);}
\draw[teal] (0,1.06)--(0,1.25)--(15,1.25)--(15,1.06);
\node[above,teal,inner sep=1pt] at (7.5,1.25) {Starting block};
\draw[teal] (16,1.06)--(16,1.25)--(32,1.25)--(32,1.06);
\node[above,teal,inner sep=1pt] at (24,1.25) {$V=(\str{ab})^{8}$};
\foreach \r/\i/\j/\w in {1/0/32/{(\str{ab})^{16}},2/0/33/{(\str{ab})^{16}\str{a}},3/1/35/{(\str{ba})^{17}}}{
\node[anchor=east,inner sep=1pt] at (-.9,-\r) {$\w$};
\draw[teal,thick] (\i,-\r)--(\j,-\r);
\fill[teal] (\i,-\r) circle (2pt);
\fill[clay] (\j,-\r) circle (2.2pt);
}
\end{tikzpicture}
\caption{For $x=32$, the three occurrences from reachable starts in $\ints{0}{15}$ share $V=S(16,32]$.}
\label{fig:common}
\end{figure}

\paragraph{One period and one list per block.}
We say that $w\in D_x$ has a \emph{short period} if $p=\per(w)\le x/16$.
For such a word let $u$ be the lexicographically smallest rotation of $w(0,p]$. We say $u[a+1]$
is at \emph{phase} $a$ for $0\le a<p$. Since $u$ is primitive,
$w$ starts at a unique phase in the infinite repetition of $u$.
For each $u$ we store the pairs of starting phases and word lengths.
In Fig.~\ref{fig:common} all three words give $u=\str{ab}$. Their
pairs are $(0,32)$, $(0,33)$, and $(1,34)$, respectively.

Since $|V|=x/2\ge 2p$, Lemma~\ref{lem:period} gives $\per(V)=p$
for any such occurrence, and $V(0,p]$ is a rotation of $u$.
Thus $V$ determines the list. We compute $p=\per(V)$. If $p\le x/16$,
we look up the lexicographically smallest rotation $u$ of $V(0,p]$
in the trie of representatives for $D_x$. If $p>x/16$ or there is no
such list, no word of short period in $D_x$ starts in the block.

Otherwise let $c$ be the smallest boundary in $S$ such that
$z+x/2\le c\le z+x-p$ and $\txt{c}{c+p}=u$. It exists since $|V|\ge2p$.
We extend $V$ with period $p$ as far as possible in both directions
within $\txt{z}{\min(n,z+3x)}$ to obtain $\txt{l}{e}$.
Every such occurrence contains $V$ and ends before $z+3x$, so it
lies in this extension. The phase at $i+1$ is $(i-c)\bmod p$.
Thus for a start $i\ge l$ in the block and $i<j\le e$,
\begin{equation}\label{eq:pairs}
 \txt{i}{j}\text{ is a word on the list for }u
 \quad\Longleftrightarrow\quad
 ((i-c)\bmod p,j-i)\text{ is on the list}.
\end{equation}

\paragraph{From occurrences to sumsets.}
For $0\le a,b<p$, write the start as $i=z+a+pt$ and the length as
$j-i=b+ps$, where $t,s$ are nonnegative integers. Adding gives
\[
            j=z+a+b+p(t+s).
\]
For fixed $a$, the starting phase $(i-c)\bmod p=(z+a-c)\bmod p$
is independent of $t$. Thus we can combine \emph{every} reachable
start $i\ge l$ of this residue with \emph{every} length on the list
for its phase, discarding ends beyond $e$. More precisely, let
\begin{align*}
 A_a&=\{t\mid l\le z+a+pt<z+x/2,\ P[z+a+pt]=1\},\\
 B_{a,b}&=\{s\mid ((z+a-c)\bmod p,b+ps)
                       \text{ is a stored pair for }u\}.
\end{align*}
For each $h$ in the \emph{sumset} $A_a+B_{a,b}=\{t+s\mid t\in A_a,
s\in B_{a,b}\}$, we mark $j=z+a+b+ph$ if $j\le e$.
By~\eqref{eq:pairs} this gives exactly the required ends.
In Fig.~\ref{fig:common}, $p=2$, $c=16$, and $A_0=A_1=\{0\}$.
For instance, $(1,34)$ gives $B_{1,0}=\{17\}$, so the start at
1 gives the end $1+2\cdot17=35$.

Now add $\str{abab}$ and $(\str{ab})^{18}$ to the dictionary of
Fig.~\ref{fig:common}. For $a=b=0$, the reachable starts are
$0,4,8,12$ and the lengths are 32 and 36. Dividing by 2 gives
$A_0=\{0,2,4,6\}$ and $B_{0,0}=\{16,18\}$ (Fig.~\ref{fig:sumends}).
\begin{figure}[htb]
\centering
\begin{tikzpicture}[x=1.48cm,y=.50cm,>=Stealth,font=\small]
\fill[clay!10,rounded corners=2pt] (1.58,.44) rectangle (2.42,-3.54);
\foreach \r/\s in {0/16,1/18}{
\node[anchor=east] at (-.65,-\r) {$A_0+\{\s\}$};
\foreach \t in {0,2,4,6}{
\pgfmathtruncatemacro{\pos}{(\s+\t-16)/2}
\node at (\pos,-\r) {$\t+\s$};
}}
\draw[slate!75] (-.5,-1.53)--(4.5,-1.53);
\node[anchor=east] at (-.65,-2.08) {$h\in A_0+B_{0,0}$};
\node[anchor=east] at (-.65,-3.08) {Ending boundary $2h$};
\foreach \i/\v/\w in {0/16/32,1/18/36,2/20/40,3/22/44,4/24/48}{
\node[teal] at (\i,-2.08) {$\v$};
\node[clay] at (\i,-3.08) {$\w$};
}
\end{tikzpicture}
\caption{Eight occurrences give five ends for $a=b=0$. The shaded column gives
$8\to40$ and $4\to40$ from the beginning of Section~\ref{sec:simple}, since $4+16=2+18=20$.
Changing $S[41]$ from $\str{a}$ to $\str{b}$ gives $e=40$, so we discard 44 and 48.}
\label{fig:sumends}
\end{figure}

Two subsets of $\ints{0}{m-1}$ can give $\Theta(m^2)$ pairs but at most
$2m-1$ sums. The following lemma, proved in Section~\ref{sec:sumset},
lets us avoid listing the pairs.
\begin{lemma}\label{lem:sumset}
Given an integer $m\ge1$ and $A,B\subseteq\ints{0}{m-1}$, we can compute
$A+B=\{a+b\mid a\in A,\ b\in B\}$ deterministically in
$O(m^{4/3})$ time without matrix multiplication or the FFT.
\end{lemma}

\begin{proof}[Proof of Lemma~\ref{lem:block}]
Let $r=x/p$. All summands and sums are $O(r)$.
Forming all $A_a$ takes $O(pr)=O(x)$ time.
For large $p$ there are few starts per residue, and for small $p$
there are few pairs of residues.

Each stored pair fixes $a,b,s$, so we can try all $O(r)$ elements
of $A_a$ for each of at most $k$ pairs in $O(kr)$ time.
Alternatively, Lemma~\ref{lem:sumset} computes all $p^2$ sumsets in
$O(p^2r^{4/3})=O(x^2/r^{2/3})$ time, with $O(k+p^2r)$ time to
prepare the inputs. We use the first method if $kr\le p^2r^{4/3}$,
equivalently $k^3\le xp^5$, and the second otherwise.
In Fig.~\ref{fig:sumends}, $k=4$ and $4^3\le32\cdot2^5$, so we
try the starts directly for each stored pair. Including the words with no short period, the time per block is
$O(x+k+\min\{kr,x^2/r^{2/3}\})$.

The two terms in the minimum vary in opposite directions with $r$.
Since $k\le M/x$, taking the weighted geometric mean eliminates $r$, giving
\[
 \min\{kr,x^2/r^{2/3}\}
 \le (Mr/x)^{2/5}(x^2/r^{2/3})^{3/5}
 = M^{2/5}x^{4/5}.
\]
Since $x\le M$ and $k\le M/x<x^2$, both $x$ and $k$ are
$O(M^{2/5}x^{4/5})$, as required.

\emph{Preprocessing.} We find smallest periods by the prefix function algorithm~\cite{KMP}
and extend each $V$ in $O(x)$ time. In the suffix tree of two copies
of a period, the first $p$ characters of the lexicographically first
suffix starting in the first copy give the smallest rotation.
We group representatives by a trie and append pairs in arbitrary
order. Since the blocks contribute $O(n)$ characters per class,
this takes $O(M+n\log M)$ time including all tries
(Appendix~\ref{app:strings}), even if we prepare the same lists and
extensions for $x^3\le M$ in Section~\ref{sec:periodic}.
\end{proof}

Section~\ref{sec:cross} uses $\Report$ only for blocks that can
contribute an edge to a later interval.
For occurrences within an interval, Section~\ref{sec:periodic}
uses the same lists to represent~\eqref{eq:pairs} by matrices.
\par\endgroup

\newpage
\begingroup
\linespread{0.96}\selectfont
\setlength{\abovedisplayskip}{5pt plus 2pt minus 2pt}
\setlength{\belowdisplayskip}{5pt plus 2pt minus 2pt}
\setlength{\intextsep}{7pt plus 1pt minus 2pt}
\subsection{Computing a sumset by counting subsets}\label{sec:sumset}

We split a set into two parts, one for each summand. We first
allow overlap and then apply inclusion--exclusion.

\begin{proof}[Proof of Lemma~\ref{lem:sumset}]
Assume $m\ge2$, as $m=1$ is immediate. Let $\alpha(a)$ be the
$\ell=\ceil{\log_8 m}$ base-8 digits of $a$, least significant first.
Before carrying, each digit sum lies in $\ints{0}{14}$. We test all
$15^\ell$ vectors of digit sums together by the subset convolution of
Bj{\"o}rklund et al.~\cite{BHKK}.

\smallskip\noindent\textbf{Digits as color counts.}\enspace%
For $\tau\in\{0,\ldots,14\}^\ell$, take $\tau_i$ distinct elements
of color $i$ for $0\le i<\ell$. Then $\alpha(a)+\alpha(b)=\tau$
iff we can split the elements into two disjoint subsets with color
counts $\alpha(a)$ and $\alpha(b)$. To illustrate Lemma~\ref{lem:sumset},
take $A=A_0$, $B=B_{0,0}$ from Fig.~\ref{fig:sumends} and $m=19$.
Then $2+18=20$ corresponds to
$(2,0)+(2,2)=(4,2)$. We need four elements for the units and two
for the eights (Fig.~\ref{fig:partition}).

\begin{figure}[htb]
\centering
\begin{tikzpicture}[x=.63cm,y=.46cm,font=\small]
\foreach \offset/\title in {0/{Disjoint and covering},11.25/{One overlap and one omission}}{
\begin{scope}[shift={(\offset,0)}]
\node at (2.85,1.82) {\title};
\node[teal,font=\footnotesize] at (1.5,.78) {Units};
\node[clay,font=\footnotesize] at (5.35,.78) {Eights};
\draw[teal] (-.36,.27)--(3.36,.27);
\draw[clay] (4.48,.27)--(6.22,.27);
\node[anchor=east] at (-.55,-.46) {$2$};
\node[anchor=east] at (-.55,-1.60) {$18$};
\foreach \col in {0,1,2,3}{
\foreach \row in {-.46,-1.6}{\draw[teal!70] (\col,\row) circle (3.4pt);}}
\foreach \col in {4.85,5.85}{
\foreach \row in {-.46,-1.60}{\draw[clay!80] (\col,\row) ++(-3.3pt,-3.3pt) rectangle ++(6.6pt,6.6pt);}
\fill[clay] (\col,-1.60) ++(-3.3pt,-3.3pt) rectangle ++(6.6pt,6.6pt);}
\foreach \col in {0,1}{\fill[teal] (\col,-.46) circle (3.4pt);}
\end{scope}}
\foreach \col in {2,3,12.25,13.25}{\fill[teal] (\col,-1.60) circle (3.4pt);}
\draw[slate,dashed,rounded corners=2pt] (11.91,.04) rectangle (12.59,-2.09);
\draw[slate,dashed,rounded corners=2pt] (13.91,.04) rectangle (14.59,-2.09);
\end{tikzpicture}
\caption{Each column represents one element. A filled symbol means
that the corresponding subset contains it. Both pairs have total
size six. Only the pair on the left covers all six elements.}
\label{fig:partition}
\end{figure}

\smallskip\noindent\textbf{Counting covers.}\enspace%
For a vector $\alpha$ let $|\alpha|=\sum_i\alpha_i$ and put
$\binom{\tau}{\alpha}=\prod_i\binom{\tau_i}{\alpha_i}$, taking
a factor to be zero when $\alpha_i>\tau_i$. For $0\le j\le14\ell$
we compute
\[
 F_j(\tau)=\sum_{\substack{a\in A\\|\alpha(a)|=j}}
                   \binom{\tau}{\alpha(a)},\qquad
 G_j(\tau)=\sum_{\substack{b\in B\\|\alpha(b)|=j}}
                   \binom{\tau}{\alpha(b)},\qquad
 H_j(\tau)=\sum_{h=0}^j F_h(\tau)G_{j-h}(\tau).
\]
Here $F_j$ counts size-$j$ subsets with digit vectors from $A$, and
$G_j$ does the same for $B$. Hence $H_j$ counts ordered pairs of
total size $j$, allowing overlap. We write $\nu\le\tau$ for an integer
vector $\nu$ satisfying $0\le\nu_i\le\tau_i$ for all $0\le i<\ell$.
By inclusion--exclusion,
\[
 J_j(\tau)=\sum_{\nu\le\tau}(-1)^{|\tau|-|\nu|}
                         \binom{\tau}{\nu} H_j(\nu)
\]
counts the pairs covering the set. For each of the $\binom{\tau}{\nu}$
subsets with color counts $\nu$, $H_j(\nu)$ counts the pairs contained
in it. If a pair misses an element,
allowing or excluding this element gives two contributions of opposite
signs. For $j=|\tau|$, a covering pair is necessarily disjoint.
Consequently $J_{|\tau|}(\tau)>0$ iff
$\alpha(a)+\alpha(b)=\tau$ for some $a\in A$, $b\in B$.
For every such $\tau$ we mark $\sum_{i=0}^{\ell-1}8^i\tau_i$.
This gives the ordinary sum, including carries.

In Fig.~\ref{fig:partition}, each subset for $2+18$ can choose two
of the four units independently. To cover all four, the second must
take the two left by the first. The sum $4+16$ gives one more pair.
Thus $H_6((4,2))=\binom42^2+1=37$ and $J_6((4,2))=\binom42+1=7$.
The seven partitions correspond to two occurrences, $4\to40$ and
$8\to40$. The positive count tells us to mark 20, giving just one end, 40.

As an example with a carry, let $m=8$, $A=\{7\}$ and $B=\{3\}$.
The count is $\binom{10}{7}=120$ and the only marked integer is 10.

\smallskip\noindent\textbf{Computing all counts.}\enspace%
For $F_j$ we start with the indicator of digit vectors of weight
$j$ from $A$. Along each coordinate in turn we replace each
length-15 array $(f_0,\ldots,f_{14})$ by
$(\sum_{h=0}^t\binom{t}{h}f_h)_{t=0}^{14}$.
After all coordinates the product of binomial coefficients gives
$F_j$. The same procedure gives $G_j$, and inserting signs
$(-1)^{t-h}$ gives $J_j$ from $H_j$.

Each of $\ell$ coordinates takes $O(15^\ell)$ scalar operations
per weight. Over all $O(\ell)$ weights this gives $O(15^\ell\ell^2)$
operations. The same bound holds for all $H_j$ together.
Each coordinate increases absolute values by at most a factor of
$2^{14}$, and each $H_j$ sums $O(\ell)$ products. Thus $O(\ell)$ bits
suffice throughout. Schoolbook multiplication gives a total time of
$O(15^\ell\ell^4)=O(m^{4/3})$ since $15^3<8^4$.
\end{proof}
\par\endgroup

\newpage
\section{Towards a polynomial speedup}\label{sec:interval}

By Lemma~\ref{lem:block}, processing all blocks of $D_x$ costs
$O(nC(x)/x)$ time after preprocessing, where
\[
             C(x)/x=\min\{x,M^{2/5}/x^{1/5}\}.
\]
The two terms agree at $x=M^{1/3}$ and their minimum decreases
as we move away from this value. Thus it suffices to improve the time
for $x$ near $M^{1/3}$. Even then we can use $\Report$ for occurrences
crossing interval boundaries, as we show below using~\eqref{eq:ends}
and Lemma~\ref{lem:block}.

\subsection{Partitioning the text and the dictionary}\label{sec:partition}

We choose two thresholds $L$ and $H$, polynomially smaller and
larger than $M^{1/3}$, respectively. Our goal is a total time of
$O(M)+\soft(nL)$. We partition the boundaries of $S$ into intervals
of $H$ boundaries. When $x$ is close to $M^{1/3}$, only a small
fraction of the blocks can contribute an edge to a later interval.
Within each interval we can afford to enumerate all occurrences of
words shorter than $L$, since there are at most $L-1$ such words
per starting boundary. Hence we need a faster method only for
internal occurrences with lengths in $[L,H)$.

Recall that $Q$ is the largest power of two at most $M^{1/3}$.
We use $F\le L$ for repeated predecessor searches. The three costs of
batching products and correcting their outputs in Section~\ref{sec:total}
will have the same order. For a power of two $Z\ge1$, let
\begin{equation}\label{eq:scale}
 L=Q/Z,\qquad H=QZ^{47},\qquad \rho=H/L=Z^{48},\qquad F=L/\rho.
\end{equation}
We take the largest such $Z$ with $L\ge\rho^{68}$, or equivalently
$Z^{3265}\le Q$, since $3265=48\cdot68+1$.
For sufficiently large $M$ we have $Z\ge2$ and hence $F<L<H$.
When $Z=1$, we have $F=L=H=Q$.
Section~\ref{sec:allcounts}
explains the condition on $L$, and Table~\ref{tab:exponents} summarizes
the choices. We do not attempt to optimize the exponent.

If $n<H$, we can enumerate all occurrences in $O(M+n^2)=O(M)$ time
since $H^2=Q^2Z^{94}\le Q^3\le M$. Assume $n\ge H$ and partition
$0,\ldots,n$ into consecutive intervals of size $H$, except possibly
the last. An edge is \emph{internal} if both ends lie in one interval
(Table~\ref{tab:scale}).

\begin{table}[htb]
\centering
\caption{Internal edges by word length. We count incoming edges by matrix
multiplication. Only products within a rank may need earlier values on a chain.}\label{tab:scale}
\small\renewcommand{\arraystretch}{1.2}
\begin{tabular*}{\linewidth}{@{\extracolsep{\fill}}lll@{}}
\toprule
Word length & Computing the ranks & Computing reachability\\
\midrule
$[1,F)$ & Enumerate edges & Enumerate edges\\
$[F,L)$ & Count edges from boundary vertices & Enumerate edges\\
$[L,H)$ & Count edges from auxiliary vertices & Direct propagation or matrix products\\
$[H,\infty)$ & No internal edges & No internal edges\\
\bottomrule
\end{tabular*}
\end{table}

\subsection{Occurrences crossing an interval boundary}\label{sec:cross}

\begin{lemma}\label{lem:cross}
Suppose that the intervals are processed from left to right.
Before starting each interval we can find all its boundaries $j$
with an incoming edge from an earlier interval whose source $i$
satisfies $P[i]=1$. The total time is $O(M+nQ/Z^{47/5})$.
\end{lemma}
\begin{proof}
Recall that $\Report(x,z)$ needs all bits of the block.
We therefore assign each block of Section~\ref{sec:simple} to the interval
$I$ containing its \emph{last} boundary $d$. Let $b=\max I$.
Once we have computed all bits of $I$, we can skip any such block
with $b=n$, $z+x>n$, or $d+2x-1\le b$, by~\eqref{eq:ends}.
For each remaining block we call $\Report(x,z)$ before starting the next
interval and mark all returned $j>b$, retaining all earlier marks.

All bits read by the call are known since $d\le b$. Consider a
crossing edge $i\to j$ with $P[i]=1$ and $\txt{i}{j}\in D_x$.
Let $d$ end the block containing $i$ and let $b$ end the interval containing $d$.
If $x\le H$, then $h_x$ divides $H$, so $i$ and $d$ belong to the
same interval and $j>b$. If $x>H$, the block may span several
intervals, but
\[
            j-d\ge x-h_x+1=x/2+1>H-1\ge b-d.
\]
Thus in both cases $j>b$. By~\eqref{eq:ends} the block is processed
and $j$ is marked before we start its interval. Conversely, each
mark retained from the call comes from a reachable $i\le d\le b<j$.

For $x<H$, only blocks with $d$ among the last $2x$ boundaries of
$I$ can require a call. There are at most four such blocks per full
interval. For $x\ge H$ there are $O(n/x)$ blocks in all. Thus we
make $O(n/\max\{H,x\})$ calls per class. By Lemma~\ref{lem:block}
these take
\[
 O\left(nM^{2/5}\left(\frac1H\sum_{x<H}x^{4/5}
                       +\sum_{x\ge H}x^{-1/5}\right)\right)
 =O\left(\frac{nM^{2/5}}{H^{1/5}}\right)
 =O(nQ/Z^{47/5}),
\]
since $M=\Theta(Q^3)$ and $H=QZ^{47}$. Preprocessing and assigning
the blocks take $O(M+n\log M)$ time, covered by the stated bound
since $M^{2/5}/H^{1/5}\ge M^{1/5}$.
\end{proof}

In Fig.~\ref{fig:common}, $M=100$ and $H=Q=4$.
When we finish $\ints{12}{15}$, we call $\Report(1,15)$ and
$\Report(32,0)$. The latter reads the bits of four intervals,
from 0 through 15. It marks 32, 33, and 35 before we start
$\ints{32}{35}$.

\subsection{The graph of an interval}\label{sec:graph}

Let $I$ be an interval. We associate a \emph{boundary vertex} $v_i$
with each boundary $i\in I$. For each such $i$ and each nonempty
class $D_x$ with $L\le x<H$, we also introduce an \emph{auxiliary
vertex} $u_{i,x}$ and an edge $v_i\to u_{i,x}$, even if $u_{i,x}$
has no outgoing edge.
For each occurrence $(i,j)$ of a word in $D_x$ with $i,j\in I$,
we introduce the edge
\[
       v_i\to v_j\quad\text{if }x<L,\qquad
       u_{i,x}\to v_j\quad\text{if }x\ge L.
\]
The resulting graph is denoted by $G_I$. An edge from boundary
$i$ to boundary $j$ has length $j-i$, possibly zero.
Starting from $v_j$ for each $j$ reported by Lemma~\ref{lem:cross}
and from $v_0$ in the first interval, reachability at $v_i$ gives
$P[i]$. Since $v_i$ is the only predecessor of $u_{i,x}$, the two
vertices have the same reachability bit.

\begin{figure}[htb]
\centering
\begin{tikzpicture}[x=.88cm,y=.87cm,>=Stealth,font=\small,
 v/.style={draw=black!75,fill=white,rounded corners=2pt,minimum width=8mm,minimum height=6mm},
 u/.style={v,draw=teal,fill=teal!8}]
\foreach \i in {0,2,4,6,8,10,12}
  \node[v] (v\i) at (\i,0) {$v_{\i}$};
\node[u] (u0) at (0,1.48) {$u_{0,4}$};
\node[u] (u4) at (4,1.48) {$u_{4,4}$};
\node[u] (u8) at (8,1.48) {$u_{8,4}$};
\node[u] (long) at (0,-1.44) {$u_{0,8}$};
\foreach \i/\j in {0/2,2/4,4/6,6/8,8/10,10/12}
  \draw[->] (v\i)--(v\j);
\foreach \i/\j in {0/4,4/8,8/12}{
  \draw[teal,thick,->] (v\i)--(u\i);
  \draw[teal,thick,->] (u\i)--node[pos=.43,above,sloped] {$\str{abab}$}(v\j);}
\draw[->,clay,thick] (v0)--(long);
\draw[->,clay,thick] (long)--node[pos=.48,below,sloped] {$(\str{ab})^4$} (v8);
\end{tikzpicture}
\caption{Part of $G_I$ for $S=(\str{ab})^6$, $D=\{\str{ab},\str{abab},
(\str{ab})^4\}$. For illustration we take $I=\ints{0}{12}$, $L=4$ and
$H=16$ independently of~\eqref{eq:scale}. The horizontal edges represent $\str{ab}$.
For $x=8$, a path leaving $u_{0,8}$ reaches $v_8$, beyond the first
block of boundaries $0,\ldots,3$.}\label{fig:graph}
\end{figure}

For $F\le x<H$, the blocks of Section~\ref{sec:simple} have $x/2$
boundaries each, except possibly for the last block. Each lies in
one interval. By~\eqref{eq:ends} every edge representing a word
in $D_x$ ends strictly to the right of its starting block.

The auxiliary vertices have the following property, which we use
in Lemma~\ref{lem:correctcount}. Fix $x$ with $L\le x<H$. A path
may visit several boundary vertices in a block, but it visits at most
one auxiliary vertex $u_{i,x}$ in that block. Indeed, on leaving
$u_{i,x}$ the path advances by at least $x$ characters.

For example, in Fig.~\ref{fig:graph}, $v_0$ and $v_2$ lie on the
same path and in the first block for $x=8$. The word $(\str{ab})^4$
starts at both boundaries. A path leaving $u_{0,8}$ goes directly
to $v_8$ and hence cannot visit $u_{2,8}$ (omitted from the figure).

\newpage
\subsection{Our strategy for processing the intermediate lengths}\label{sec:idea}

Listing all internal edges of the graphs $G_I$ may exceed our
time bound of $O(M)+\soft(nL)$. We describe how to process the
edges for $L\le x<H$ without listing them all.

\paragraph{Reusing occurrence matrices.}
We represent occurrences by a Boolean matrix with rows for starting
boundaries and columns for ending boundaries. Multiplying a row
vector of reachability bits by this matrix propagates them along
the corresponding edges. If several vectors use the same matrix,
we can stack them as rows and compute their products together.
For $t\le q$ vectors and a common $q\times q$ matrix, Strassen's
algorithm~\cite{Strassen} takes $O(q^2t^{13/16})$ arithmetic operations.

In Section~\ref{sec:matrices} we represent each class $D_x$ by
$\soft(n/x)$ applications of $O(x)\times O(x)$ matrices.
For words of smallest period greater than $x/16$, we choose one
cut per word so that all occurrences induce cuts at only
$\soft(n/x)$ text boundaries. For smallest periods $p\le x/16$,
we use the lists of phases and lengths of Section~\ref{sec:block}
to specify the matrices. A batch may contain just one product for
a given matrix. We handle sparse matrices directly and bound the total
cost for the others in terms of $M$ (Lemma~\ref{lem:group}).

\paragraph{Chains of auxiliary vertices.}
Even when several products use the same matrix, an input to one
product may depend on the output of another in the same batch.
For instance, for $S=\str{abbc}$ and $D=\{\str{ab},\str{bc}\}$,
the edge $(0,2)$ determines $P[2]$, which is needed for $(2,4)$.
Observe that $P[0],\ldots,P[4]$ are $1,0,1,0,1$, whereas the bits
along any directed path are nondecreasing.

This observation suggests that we use the bit of an earlier vertex
on a path whenever the bit of a later vertex is unknown.
To this end, in Section~\ref{sec:ranks} we find disjoint chains of auxiliary
vertices, each lying on a directed path. We assign ranks to all
vertices so that ranks are nondecreasing along edges and increase
strictly upon entering an auxiliary vertex outside the chains.
When we process the ranks in increasing order, the unique
predecessor of each such vertex already has its final bit.
Hence only vertices on chains can supply unknown inputs to
products within a rank.

We find the chains before computing reachability. A backward search
either extracts a long chain or decreases a rank bound at one
boundary. Jin~\cite{Jin} samples vertices in each layer to find a
set of reachable states containing all states with many reachable
predecessors. Our search needs only a predecessor of a given rank.
We count such predecessors deterministically in all intervals at
once. For this purpose we use the matrices of Section~\ref{sec:matrices}
also for $F\le x<L$.

\paragraph{Bounding the number of corrections.}
Consider the products within a rank. For each rank and length
class, we form batches of at most $B$ consecutive products in
starting-block order and group them by matrix, where $B\ge1$
is an integer. For a fixed chain and class, let $a_1,\ldots,a_m$
be the bits of the distinct chain vertices supplying inputs to
these batches, in chain order over all ranks. We use $a_{i-B}$ in place of $a_i$,
where $a_j=0$ for $j\le0$. Since $a_{i-B}\le a_i$, the only error
is to miss a 1. We propagate it when the vertex is finalized.
Only the first $B$ ones in the sequence can require a correction,
regardless of the number of batches.

The bit $a_{i-B}$ is already known when we evaluate the batch.
For $i\le B$ this follows from our convention. For $i>B$, the
$B+1$ vertices corresponding to $a_{i-B},\ldots,a_i$ occupy
distinct blocks by Section~\ref{sec:graph}.
If the earlier vertex has lower rank, its bit is already known.
Otherwise all $B+1$ blocks contribute products at the same rank.
Since a batch contains at most $B$ consecutive products, the
earlier vertex lies in a block preceding the batch.
In Section~\ref{sec:answers} we add a subinterval index to each rank
so that each correction stays within one subinterval. We then use
the costs of batching and correcting the products to choose the
parameters and prove Theorem~\ref{thm:main}.

\newpage
\begingroup
\linespread{0.966}\selectfont
\setlength{\abovedisplayskip}{6pt plus 2pt minus 2pt}
\setlength{\belowdisplayskip}{6pt plus 2pt minus 2pt}
\setlength{\intextsep}{8pt plus 1pt minus 2pt}
\section{Representing occurrences by matrices}\label{sec:matrices}

To reuse a matrix as described in Section~\ref{sec:idea}, we align
occurrences at different positions of $S$ either at a chosen cut in
the word or by their phase in a periodic substring.

Let $D_x$ be a length class with $F\le x<H$, and let
$M_x=\sum_{w\in D_x}|w|$.
An \emph{application} of a Boolean matrix specifies an interval
of its rows and an interval of its columns, together with maps
from these rows and columns to starting and ending boundaries,
respectively. Each map is a translation, possibly after a reversal.
A 1 in the specified part of the matrix represents an occurrence.
The same matrix may have many applications at different positions
of $S$. For a fixed application we may compute several products
by further restricting its rows and columns.

\begin{lemma}\label{lem:representation}
For every $F\le x<H$ we can represent all internal occurrences of
words in $D_x$ by $\soft(n/x)$ applications of matrices of dimensions
$O(x)\times O(x)$. Each application has its starting boundaries in
one block and both ends in one interval. Every internal occurrence
is represented exactly once.

Each word is assigned to one matrix. A matrix with $k$ assigned
words has a parameter $1\le p\le x$ and
\begin{equation}\label{eq:K}
                  K=kx/p,\qquad
                  \sum_A k_A\le M_x/x,
\end{equation}
where $k_A$ is the number of words assigned to $A$ and the sum
is over the matrices for $D_x$. Each matrix has $O(K)$ nonzero
entries, which we can enumerate in $O(x+K)$ time. We can access
an entry in $O(\log M)$ time and construct the representation for
all classes in $O(M)+\soft(n)$ total time.
\end{lemma}

For a matrix $A$, we denote its parameters $K$ and $p$ by $K_A$
and $p_A$, respectively. We take $p=x$ for words $w$ with
$\per(w)>x/16$ and $p=\per(w)$ otherwise. Note that $Kp=kx$,
and hence $\sum_A K_Ap_A\le M$ over all classes. This is the
property we need in Lemma~\ref{lem:group} to handle several
matrices in a batch. We prove Lemma~\ref{lem:representation}
in the next two subsections.

\subsection{Choosing one cut per word}\label{sec:cut}

We first consider the words $w\in D_x$ with $\per(w)>x/16$.
For each such word we choose an integer $k_w$, $0<k_w<|w|$.
Our aim is to find a small set $C$ of boundaries such that, for
every occurrence $(i,j)$ of $w$, we have $i+k_w\in C$.
In particular, the same cut in the word must work for all its
occurrences.

\begin{lemma}\label{lem:cut}
After the simultaneous alphabet reduction of Appendix~\ref{app:strings},
we can find the cuts and $C$ in $O(M_x+n)$ time per class, with
$|C|=O((n/x)\log M)$.
\end{lemma}
\begin{proof}
Let $d=x/4$, $s=x/16$, and $V=w(d,2d]$. We look for a cut
that can be found in the text without knowing the occurrence of
$w$ in advance. The choice depends on the smallest period of $V$.

\smallskip\noindent
\emph{Case 1. $\per(V)>s$.}
For each $a\in\ints{d/2}{d/2+s-1}$ consider the candidate
$w(a,a+2d]$. Each candidate contains $V$. If two candidates
coincide, then the difference between their starting boundaries
gives a period of $V$ smaller than $s$. Thus we have $s$ distinct
candidates for each word.

A single candidate $y$ can supply a cut for several words.
Let $a_y$ be the number of remaining words having $y$ as a
candidate, and $f_y$ the number of occurrences of $y$ in $S$.
We can handle all $a_y$ words by adding to $C$ the starting
boundaries of these $f_y$ occurrences. Indeed, if $y$ starts at
$k_w$ in $w$, each occurrence $(i,j)$ of $w$ gives an occurrence of
$y$ starting at $i+k_w$. Thus $f_y/a_y$ bounds the average number of new
boundaries per word. In Fig.~\ref{fig:choice}, $w_1,w_2,w_3$ share
the candidate $y$, and $z_i$ denotes the other candidate of $w_i$.

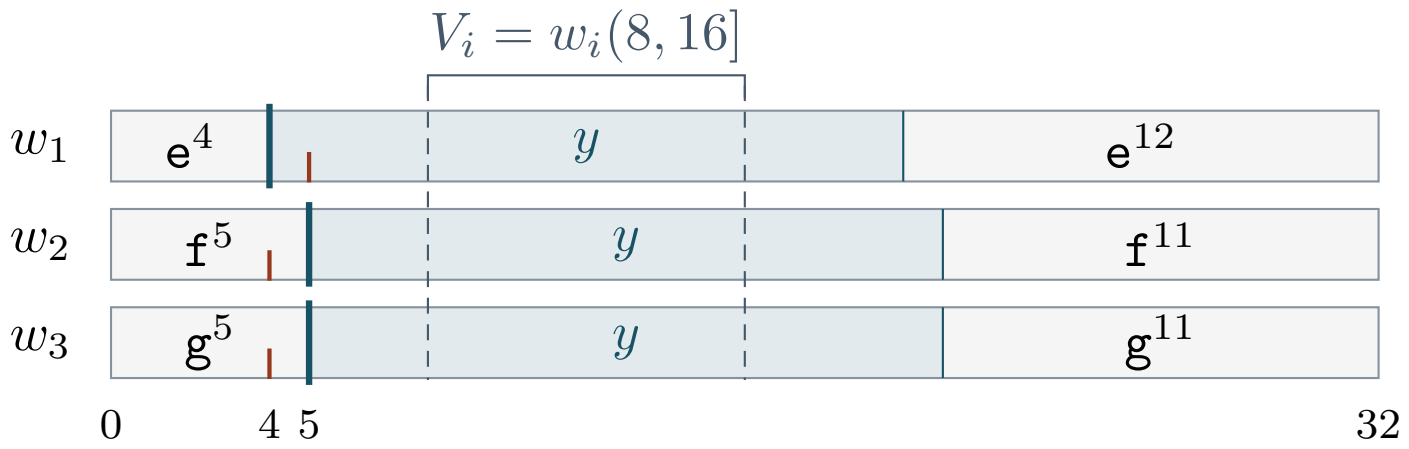
\begin{figure}[htb]
\centering
\begin{tikzpicture}[x=.262cm,y=.65cm,font=\small]
\foreach \j/\i/\a/\b/\c/\h in {2/1/4/5/e/12,1/2/5/4/f/11,0/3/5/4/g/11}{
  \node[anchor=east] at (-.48,\j) {$w_{\i}$};
  \fill[black!4] (0,\j-.36) rectangle (32,\j+.36);
  \fill[teal!12] (\a,\j-.36) rectangle (\a+16,\j+.36);
  \draw[slate!65] (0,\j-.36) rectangle (32,\j+.36);
  \draw[teal,very thick] (\a,\j-.43)--(\a,\j+.43);
  \draw[teal] (\a+16,\j-.36)--(\a+16,\j+.36);
  \draw[clay,thick] (\b,\j-.37)--(\b,\j-.06);
  \node at (.5*\a,\j) {$\str{\c}^{\a}$};
  \node[text=teal] at (\a+8,\j) {$y$};
  \node at (24+.5*\a,\j) {$\str{\c}^{\h}$};}
\draw[slate,thin,densely dashed] (8,2.62)--(8,-.38) (16,2.62)--(16,-.38);
\draw[slate] (8,2.49)--(8,2.72)--(16,2.72)--(16,2.49);
\node[slate] at (12,3.12) {$V_i=w_i(8,16]$};
\foreach \i in {0,4,5,32} \node[font=\scriptsize] at (\i,-.83) {$\i$};
\draw[slate!45] (34.2,-.62)--(34.2,2.83);
\begin{scope}[shift={(36,0)},x=1.10cm,y=.65cm]
\node at (.12,2.49) {$q$};
\node at (1.08,2.49) {$f_q$};
\node at (2.00,2.49) {$a_q$};
\node at (3.17,2.49) {$f_q/a_q$};
\draw[slate!65] (-.26,1.95)--(3.84,1.95);
\fill[teal!10] (-.26,.93) rectangle (3.84,1.91);
\foreach \j/\t/\f/\a/\r in {1.42/y/3/3/1,.35/z_i/2/1/2}{
  \node at (.12,\j) {$\t$};
  \node at (1.08,\j) {$\f$};
  \node at (2.00,\j) {$\a$};
  \node at (3.17,\j) {$\r$};}
\node[font=\footnotesize] at (1.82,-.60) {$i=1,2,3$};
\end{scope}
\end{tikzpicture}
\caption{Case 1 for $x=32$, $y=(\str{abcd})^4$, and $S=w_1w_2w_3z_1z_2z_3$.
In each $w_i$ the two candidates start at 4 and 5. The shaded
substring is $y$ and the short tick marks the start of $z_i$.
For each candidate $q$, $f_q/a_q$ is below the initial threshold of 48. Examining $y$ first gives
cuts $4,5,5$ in the three words and adds $4,37,69$ to $C$.}\label{fig:choice}
\end{figure}

We process the words in rounds. Let $m$ be the number of remaining
words at the start of a round. We examine their distinct candidates
once each in arbitrary order. If $a_y>0$ and
\[
                     f_y/a_y\le 2n/(sm),
\]
we choose $y$ for all $a_y$ remaining words having it as a candidate.
For each such $w$, we let $k_w$ be the unique candidate position
$a$ for which $w(a,a+2d]=y$. We add the starting boundaries of
$y$ in $S$ to $C$, remove the $a_y$ words, and update the counts
of all their candidates.
The threshold stays fixed throughout the round.

At most $m\cdot 2n/(sm)=2n/s$ boundaries are added in one round.
Let $m'$ words remain at its end. Every candidate still present
failed the test, and its count could only decrease. Thus, if
$m'>0$, the final counts satisfy
\[
 n\ \ge\ \sum_{y:a_y>0} f_y
   \ >\ \frac{2n}{sm}\sum_{y:a_y>0}a_y
   \ =\ \frac{2nm'}m .
\]
The first inequality holds since all candidates have the same length.
Hence $m'<m/2$ and $|C|=O((n/x)\log M)$ for Case 1.

We build the suffix tree of $S$ and the words separated by
distinct delimiters. In one traversal we label each relevant suffix
leaf by the locus at string depth $2d$ on its path from the root.
This identifies equal candidates and their occurrence lists in $S$.
In each round we form the incidence lists of the remaining words
and their candidates in $O(sm)$ time,
visiting only candidates in these lists. Scanning the lists and
updating the counts takes another $O(sm)$ time. The sum of $sm$
over all rounds is $O(M_x)$. Each chosen candidate is used in
only one round, so its occurrence list is scanned only once.
These lists have total length at most $n$. Thus the time is $O(M_x+n)$.

\smallskip\noindent
\emph{Case 2. $p'=\per(V)\le s$.}
We extend $V$ in both directions in $w$ as far as possible with period
$p'$. Since $\per(w)>s$, this extension is a proper substring of $w$.
We choose its left boundary as $k_w$ if it lies strictly inside $w$,
and its right boundary otherwise.

For any occurrence $(i,j)$ of $w$, its copy of $V$ has length
$x/4$ and thus contains
a whole substring $\txt{a}{a+x/8}$ with $a$ a multiple of $x/8$.
Since $x/8\ge 2p'$, Lemma~\ref{lem:period} gives this substring
the same smallest period $p'$. Extending it on the chosen side
must stop at $i+k_w$, since the character preventing further
extension lies inside this occurrence of $w$ (Fig.~\ref{fig:extend}).

\begin{figure}[htb]
\centering
\begin{tikzpicture}[x=.513cm,y=.63cm,font=\small,>=Stealth]
\fill[black!4] (6,-.46) rectangle (28,.46);
\fill[teal!8] (9,-.46) rectangle (25,.46);
\fill[teal!22] (12,-.46) rectangle (16,.46);
\foreach \i in {8,25} \fill[clay!12] (\i,-.46) rectangle (\i+1,.46);
\foreach \i in {6,...,28} \draw[slate!35] (\i,-.46)--(\i,.46);
\draw[slate!50] (6,-.46) rectangle (28,.46);
\foreach \i in {6,7,8} \node at (\i+.5,0) {$\str{c}$};
\foreach \i in {9,11,...,23}{
  \node at (\i+.5,0) {$\str{a}$};
  \node at (\i+1.5,0) {$\str{b}$};}
\foreach \i in {25,26,27} \node at (\i+.5,0) {$\str{d}$};
\node at (5.25,0) {$\cdots$};
\node at (28.75,0) {$\cdots$};
\draw[slate] (11,.61)--(11,.94)--(19,.94)--(19,.61);
\node[slate] at (15,1.38) {$V=S(11,19]$};
\draw[teal,thick] (12,-.46) rectangle (16,.46);
\foreach \i in {8,12,16,20,24}{
 \draw[teal] (\i,-.46)--(\i,-.69);
 \node[text=teal,font=\footnotesize] at (\i,-1.08) {$\i$};}
\foreach \i in {9,25} \draw[clay,very thick] (\i,.56)--(\i,-1.90);
\draw[teal,thick,->] (12,-1.70)--(9.08,-1.70);
\draw[teal,thick,->] (16,-1.70)--(24.92,-1.70);
\node[font=\footnotesize,text=teal] at (14,-1.70) {$p'=2$};
\node[clay] at (9,-2.38) {$i+k_w=9$};
\node[clay] at (25,-2.38) {$25$};
\end{tikzpicture}
\caption{Case 2 with $x=32$ and $w=\str{c}^6(\str{ab})^8\str{d}^{10}$
starting at boundary $i=3$ in $S$. The aligned substring
$S(12,16]=\str{baba}$ extends to $S(9,25]$ with period 2.
Both ends lie inside the occurrence. We choose the left end,
so $k_w=9-3=6$.}\label{fig:extend}
\end{figure}

We therefore examine every aligned substring of length $x/8$ in
$S$. If its smallest period is at most $s$, we extend it with that
period by at most $2x$ characters in each direction and add both
end boundaries to $C$. This suffices since $|w|<2x$.
There are $O(n/x)$ aligned substrings. Computing the smallest
period by the prefix function~\cite{KMP} and extending by direct
comparison take $O(x)$ time per substring or word.
\end{proof}

\paragraph{From cuts to matrices.}
By Lemma~\ref{lem:cut}, it suffices to consider occurrences whose cuts
belong to $C$. Let $w=ab$ with $|a|=k_w$. At a cut $c$, $a$ must be
a suffix of $\txt{0}{c}$ and $b$ a prefix of $\txt{c}{n}$.
We therefore construct tries for the strings $\rev{a}$ and $b$
and apply the heavy path decomposition to each. The two terminals for $\rev{a}$ and $b$ determine
a pair of heavy paths. In the matrix for this pair we store a 1
in entry $(|a|,|b|)$. Since each path contains at most one node
of a given depth, the path pair and the two depths determine $w$.

For $c\in C$, we follow $\rev{(\txt{0}{c})}$ and $\txt{c}{n}$ as far
as possible in the respective tries. The traversals yield
$O(\log^2 M)$ path pairs. For each pair with a stored matrix,
the depths visited give the row and column intervals. Row $i'$ represents
$c-i'$ and column $j'$ represents $c+j'$. Each nonzero entry in
the restricted matrix therefore represents an occurrence.
Conversely, every occurrence uniquely determines its cut and
the corresponding pair of paths.
The row interval meets $O(1)$ starting blocks.
For each such block we retain the rows in that block and the
columns in the text interval containing it. Figure~\ref{fig:cuts} shows
the same matrix at two cuts.

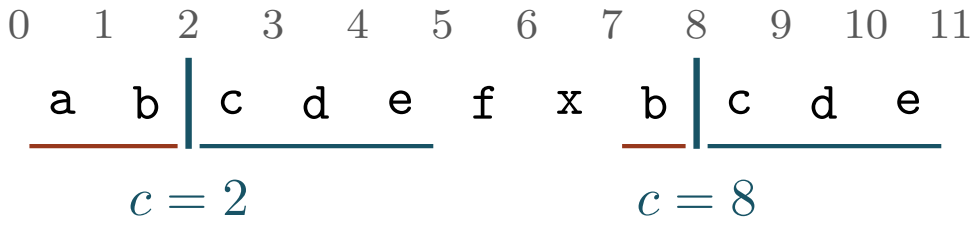
\begin{figure}[htb]
\centering
\begin{tikzpicture}[x=.56cm,y=.59cm,font=\small]
\foreach \i/\a in {0/a,1/b,2/c,3/d,4/e,5/f,6/x,7/b,8/c,9/d,10/e}{
 \node at (\i+.5,1.15){$\str{\a}$};}
\foreach \i in {0,...,11} \node[font=\scriptsize,black!65] at (\i,2.03){$\i$};
\foreach \i in {2,8} {
 \draw[teal,very thick] (\i,.63)--(\i,1.65);
 \node[teal] at (\i,.08){$c=\i$};}
\draw[clay,thick] (.12,.66)--(1.87,.66);
\draw[clay,thick] (7.12,.66)--(7.87,.66);
\draw[teal,thick] (2.13,.66)--(4.89,.66);
\draw[teal,thick] (8.13,.66)--(10.89,.66);
\node at (16.8,1.1) {$\begin{array}{c|cc}
   &\str{cd}&\str{cde}\\ \hline
   \str{b} &0&1\\
   \str{ab}&1&1
 \end{array}$};
\end{tikzpicture}
\caption{Given the cuts $\str{b}\mid\str{cde}$, $\str{ab}\mid\str{cd}$,
and $\str{ab}\mid\str{cde}$, we obtain one matrix. The reversed
left parts lie on one trie path, as do the right parts in the other
trie. At $c=2$ we use both rows. At $c=8$ we use only the first row,
giving $(8-1,8+3)=(7,11)$ for $\str{bcde}$.
The figure shows the restrictions before dividing the rows into
starting blocks.}\label{fig:cuts}
\end{figure}

All matrix records can be sorted by path pair and depths in
$O((M_x/x)\log M)$ time. We can then find a matrix or an entry
by binary search. From the two trie nodes obtained in
Appendix~\ref{app:strings}, we recover the path intervals in
$O(\log M)$ time per cut boundary. Thus the number of
applications is $\soft(n/x)$, with $O(M_x)+\soft(n)$ time per class after alphabet reduction.

\subsection{Words with a short period}\label{sec:periodic}

For each class $D_x$ we use the lists constructed in
Section~\ref{sec:block} for words $w$ with $p=\per(w)\le x/16$.
Each list corresponds to the lexicographically smallest rotation
$u$ of $w(0,p]$ and contains pairs of starting phases and lengths.
We sort each list and use it to represent one matrix.

We skip blocks with $z+x>n$. Otherwise all occurrences of words
in $D_x$ starting in the block contain $V=\txt{z+x/2}{z+x}$, so
we need at most one list. If $p=\per(V)>x/16$ or the list is absent,
we need no matrix here. Otherwise we use $u$, its leftmost starting
boundary $c$ in $V$ measured from the beginning of $S$, and the
extension $\txt{l}{e}$ as in Section~\ref{sec:block}.
The row and column indices of the matrix $A$ for $u$ range
from $-4x$ to $4x$, with
\begin{equation}\label{eq:phase}
       A[v,w]=\ind{(v\bmod p,w-v)\text{ is a stored pair for }u}.
\end{equation}
We use row $i-c$ for $i$ in the starting block with $i\ge l$, and
column $j-c$ for $z+x\le j\le e$ in the same interval of $H$
boundaries. By~\eqref{eq:pairs}, $A[i-c,j-c]=1$ iff $\txt{i}{j}$
is a word assigned to $u$. Every internal occurrence is represented
once, since it lies in the extension of its starting block.

A stored pair produces $O(x/p)$ entries, which we enumerate by
stepping through the rows of its phase. Binary search in the list
gives $O(\log M)$-time access to any entry. In addition to the
preprocessing of Lemma~\ref{lem:block}, sorting the pairs takes
$O((M_x/x)\log M)$ time. Together with the preceding subsection,
this proves Lemma~\ref{lem:representation}, since $x\ge F$ and
$\sum_x M_x\le M$.

Each application points to a matrix record storing $k$, $p$, and an
empty list for Lemma~\ref{lem:group}. Initializing these lists takes
$O(M_x/x)$ time since each matrix has at least one word.

\paragraph{Example.}
Consider the three words of $D_{32}$ in Fig.~\ref{fig:common}.
For $u=\str{ab}$ the pairs for $(\str{ab})^{16}$, $(\str{ab})^{16}\str{a}$,
and $(\str{ba})^{17}$ are $(0,32)$, $(0,33)$, and $(1,34)$, respectively.
To illustrate an internal application, suppose that the same text
occurs at the start of a longer interval. For the first block,
$V=\txt{16}{32}$ and $c=16$. The three occurrences $(0,32)$,
$(0,33)$, and $(1,35)$ give $A[-16,16]=A[-16,17]=A[-15,19]=1$.

\subsection{Computing the matrix products}\label{sec:products}

In an application for $D_x$, the row for boundary $i$ represents
$v_i$ if $x<L$ and $u_{i,x}$ otherwise. The column for $j$
represents $v_j$. We multiply a Boolean row vector by the matrix
over the integers. Section~\ref{sec:ranks} uses the resulting
counts and Section~\ref{sec:answers} tests whether they are positive.
Each product may use arbitrary subsets of the rows and columns
of its application. We assign 0 to the unused inputs and retain
only the required outputs.

\begin{lemma}\label{lem:products}
Let $A$ be a matrix for $D_x$ with parameter $p=p_A$. We can
multiply $t\ge1$ Boolean row vectors by $A$, each with its own row
and column restrictions, in time
\begin{equation}\label{eq:batch}
             \soft(xpt^{13/16}+xp^{13/16}t).
\end{equation}
\end{lemma}
\begin{proof}
First suppose that $t\le p$. Since $7^{16}<2^{45}$, Strassen's algorithm~\cite{Strassen}
multiplies two square matrices of order $t$ in $O(t^{45/16})$
arithmetic operations.
For a matrix from Section~\ref{sec:cut}, $p=x$. Partitioning the
rows and columns into groups of size $t$ thus gives
$O((x/t)^2 t^{45/16})$ arithmetic operations.
Here and below we pad the last group with zeros and round up the
dimension of a square product to a power of two.

For~\eqref{eq:phase}, write $v=\alpha+qp$ and $w=\gamma+q'p$,
where $0\le\alpha,\gamma<p$ and $q,q'$ are integers that may be
negative. Here $\alpha$ and $\gamma$ are the
starting and ending phases relative to $c$. In the notation of
Section~\ref{sec:block}, $\alpha=(z+a-c)\bmod p$ and
$\gamma=(\alpha+b)\bmod p$, since $b$ is the length modulo $p$.
For a word of length $h$ starting at phase $\alpha$, we have
$\gamma=(\alpha+h)\bmod p$ and $q'-q=\lfloor(\alpha+h)/p\rfloor$.
For an input vector $Y$ and an indeterminate $T$, let
\[
 X_\alpha(T)=\sum_q Y[\alpha+qp]T^{q+J},\qquad
 G_{\alpha,\gamma}(T)=\sum_{\substack{(\alpha,h)\text{ stored}\\
              (\alpha+h)\bmod p=\gamma}} T^{\lfloor(\alpha+h)/p\rfloor}.
\]
Here $q$ ranges over all integers with $-4x\le\alpha+qp\le4x$,
and $J=\ceil{4x/p}$ makes the exponents nonnegative.
The coefficient of $T^{q'+J}$ in $\sum_\alpha X_\alpha(T)G_{\alpha,\gamma}(T)$
is the entry of the product at column $\gamma+q'p$.
For $t$ products we multiply the $t\times p$ input matrix
by the $p\times p$ polynomial matrix $G=(G_{\alpha,\gamma}(T))_{0\le\alpha,\gamma<p}$ in
$O((p/t)^2 t^{45/16})$ operations on polynomials of degree $O(x/p)$.

Let $b_0=4(\lfloor\log M\rfloor+1)$. We evaluate the polynomials at
$2^{b_0}$ and use integer arithmetic. Each final coefficient counts
$O(x)$ rows, so there is no carry between coefficients. We sum the
partial products for each entry in a balanced binary tree. Each
computation path contains $O(\log M)$ additions or subtractions
and at most one multiplication. Intermediate integers may be negative
and have $O((x/p)\log M)$ bits. Hence each operation takes
$\soft(x/p)$ time by Harvey and van der Hoeven~\cite{HH}.
For $p=x$ in Section~\ref{sec:cut} the same argument without the
indeterminate gives $O(\log M)$ bits. We obtain the coefficients of
$G$ by looking up the stored pairs. We form the inputs and read
the final coefficients by scanning consecutive fields of $b_0$ bits
each. Each field occupies $O(1)$ words.

If $t>p$, we compute the products in $\ceil{t/p}\le 2t/p$ batches
of size at most $p$, taking $\soft(xp^{13/16}t)$ time in total.
\end{proof}

\paragraph{Example continued.}
For the three words with representative $u=\str{ab}$ in
Section~\ref{sec:periodic}, the polynomial matrix product is
\[
 (X_0,X_1)
 \begin{pmatrix} T^{16}&T^{16}\\0&T^{17}\end{pmatrix}
 =\bigl(T^{16}X_0,\ T^{16}X_0+T^{17}X_1\bigr).
\]
The term $T^{16}X_0$ in the second component comes from the word
of length 33, which advances by 16 full periods and changes the phase from 0 to 1.
In particular, the input at row $-16$ contributes to column
$17=1+2(-8+16)$ through this term.
For $1\to35$ in Fig.~\ref{fig:common}, the stored pair $(1,34)$
gives $17\in B_{1,0}$ in Section~\ref{sec:block}. Here it contributes
$T^{17}$ to $G_{1,1}(T)$, since both phases are 1.
Indeed, row $-15=1+2(-8)$ contributes to column $19=1+2(-8+17)$.

\paragraph{Products with several matrices.}
A matrix may occur just once in a batch. For a given integer $s\ge1$,
we use $\sum_A K_Ap_A\le M$ to bound the total cost for matrices
with $K>xs$. We use~\eqref{eq:group} below to count
predecessors in all intervals at once (Section~\ref{sec:allcounts}).
For reachability we process one batch at a time, handling $K\le xL$
directly and using~\eqref{eq:dense} with $s=L$ for the other matrices
(Section~\ref{sec:total}).

\begin{lemma}\label{lem:group}
Fix $F\le x<H$ and an integer $s$ with $x^{13/16}\le s\le x$.
Given a list of $T$ products for $D_x$, each specified by an
application, an input vector, and row and column restrictions,
we can compute them in time
\begin{equation}\label{eq:group}
      \soft\left(xsT+\frac Ms(x/s)^{13/3}\right).
\end{equation}
If every matrix used has $K>xs$, we also have the bound
\begin{equation}\label{eq:dense}
      \soft\left(x^{29/16}T+\frac Ms T^{13/16}\right).
\end{equation}
\end{lemma}
\begin{proof}
To group the $T$ products by matrix in $O(T)$ time, we use the
empty lists stored with the matrices. We scan the products backwards,
prepending each to the list of its matrix and recording the matrix
when its list becomes nonempty. Thus each list gives the products in
input order. Numbering them from 0 gives the row indices in
Lemma~\ref{lem:products}. We need only traverse and clear the recorded
lists, which takes $O(T)$ time.

For $K\le xs$ we enumerate the $O(K)$ nonzero entries in $O(xs)$
time per product. For $K>xs$, \eqref{eq:K} gives
\[
           \sum_{A:K_A>xs} xp_A\le\frac1s\sum_{A:K_A>xs} K_Ap_A\le M/s .
\]
For each such matrix with $t$ products, Lemma~\ref{lem:products}
gives $\soft(x^{29/16}t+xpt^{13/16})$ time since $p\le x$.
Using $t^{13/16}\le T^{13/16}$ and summing proves~\eqref{eq:dense}.

For~\eqref{eq:group}, we have $x^{29/16}t\le xst$.
If $t\ge (x/s)^{16/3}$, then $t^{3/16}\ge x/s$ and hence
$xpt^{13/16}\le x^2t^{13/16}\le xst$.
Otherwise $t^{13/16}<(x/s)^{13/3}$, so the sum of $xpt^{13/16}$ over these
matrices is at most $(M/s)(x/s)^{13/3}$.
\end{proof}

\section{Finding chains before computing reachability}\label{sec:ranks}

Recall that $v_i$ and $u_{i,x}$ have the same reachability bit.
If $v_i$ has smaller rank than $u_{i,x}$, we already know this bit
when we process the rank of $u_{i,x}$. We show how to find chains
covering all the remaining auxiliary vertices. Using the matrices
of Section~\ref{sec:matrices}, we find these chains from the edges
of the interval graphs alone, before computing reachability.

An edge representing a word is \emph{short} if its length is less
than $F$ and \emph{long} otherwise. A long edge starts at $v_i$ for
lengths below $L$, and at $u_{i,x}$ for lengths at least $L$.
Edges $v_i\to u_{i,x}$ are of neither type.

A \emph{chain} in an interval $I$ is a sequence of auxiliary vertices
lying in this order on a directed path in $G_I$. The paths witnessing
disjoint chains may intersect.

\begin{lemma}\label{lem:ranks}
Let $R\le\rho$ be a positive power of two. In $O(M)+\soft(nQ/Z)$ total time we can find
vertex-disjoint chains of at least $R$ auxiliary vertices each
and assign to every vertex $y$ a rank $r(y)\in\ints{0}{R-1}$
such that, for every edge $y\to y'$,
\begin{equation}\label{eq:order}
                    r(y')\ge r(y)+\ind{y'\in W},
\end{equation}
where $W$ is the set of auxiliary vertices belonging to no chain.
This computation uses no information on which boundaries are
reachable from earlier intervals.
\end{lemma}

By~\eqref{eq:order}, the unique predecessor of a vertex in $W$ has
strictly smaller rank. Thus only the auxiliary vertices on chains
can supply undetermined inputs at their own rank. There are
$\soft(n)$ auxiliary vertices and hence $\soft(n/R)$ chains.
We use this bound in~\eqref{eq:repairs}.

The backward search below requires a predecessor of a specified
rank. For short edges, we maintain a pointer in a list at each
boundary. For long edges, we periodically count predecessors of
each rank and account for changes since the last count.

\subsection{Extracting one chain or decreasing one bound}\label{sec:extract}

Initially $W$ consists of all auxiliary vertices. For a vertex $y$
of $G_I$, let $d_W(y)$ be the maximum number of vertices of $W$ on
a directed path ending at $y$, including $y$ if $y\in W$. The path
can start at any vertex. Observe that $d_W$ satisfies~\eqref{eq:order},
since we can extend a path ending at $y$ by any edge $y\to y'$.

If $d_W(y)<R$ for all $y$, we can use these values as the ranks.
Otherwise the vertices of $W$ on a path attaining the maximum
form a chain of length at least $R$. Recomputing all the values
$d_W(y)$ after each extraction would be costly. We maintain upper
bounds $r(y)$ on them and search backwards from a vertex of
maximum rank.

Let $l$ be the first boundary of $I$. For each $j\in I$ we
initialize the bound for $v_j$ by letting $b_j=\lfloor(j-l)/L\rfloor$.
Since the only predecessor of $u_{j,x}$ is $v_j$, we use the ranks
\begin{equation}\label{eq:rank}
       r(v_j)=b_j,\qquad
       r(u_{j,x})=b_j+\ind{u_{j,x}\in W}.
\end{equation}
Our invariant is
\begin{equation}\label{eq:bound}
                b_j\ge r(y)\quad\text{for every edge }y\to v_j.
\end{equation}
Indeed, initially $b_i\le b_j$ for $i<j$, and $b_i+1\le b_j$
whenever $j-i\ge L$, as is the case for any edge from $u_{i,x}$
to $v_j$. Equations~\eqref{eq:rank} and~\eqref{eq:bound}
imply~\eqref{eq:order}. Since each vertex in $W$ has rank at
least 1, the rank of the last vertex of any path bounds the
number of vertices of $W$ on the path. Thus $r(y)\ge d_W(y)$.

While the maximum rank $m$ is at least $R$, we search backwards
for a path containing $m$ vertices of $W$. We start at any vertex of
rank $m$ with an empty list.
\begin{enumerate}
\item If the current vertex has rank 0, finish the search successfully.
\item At $u_{i,x}$, append it to the list if it belongs to $W$,
and move to $v_i$.
\item At $v_j$ of positive rank, find a predecessor $y$ of rank
$b_j$. If one exists, move to $y$. Otherwise decrease $b_j$ by 1,
discard the list, and restart at a vertex of maximum rank if the
maximum rank is still at least $R$.
\end{enumerate}
Upon success, we reverse the list to obtain a chain and remove its
vertices from $W$. Neither outcome changes $G_I$.

\begin{lemma}\label{lem:local}
A failed search decreases the ranks of $v_j$ and all $u_{j,x}$
at just one boundary $j$. A successful search produces a chain
of exactly $m$ vertices and decreases just their ranks.
All these decreases are by one, and~\eqref{eq:bound} is preserved.
\end{lemma}
\begin{proof}
If the search fails at $v_j$, every predecessor has rank at most
$b_j-1$ by~\eqref{eq:bound} and the unsuccessful predecessor query.
Thus the decrease is valid for all incoming edges. At all other
boundaries the left-hand side of~\eqref{eq:bound} remains unchanged
and the right-hand side cannot increase.

Along the backward traversal, the rank of the current vertex drops
by one when we move from a vertex in $W$ to its predecessor and
stays the same at every other move.
Consequently, if we reach rank 0, the list contains exactly $m$
vertices. Removing these vertices from $W$ changes only their
ranks by~\eqref{eq:rank}. Again~\eqref{eq:bound} is preserved.
\end{proof}

\paragraph{Example.}
Let $S=\str{a}^{40}$, $D=\{\str{a}^4,\str{a}^{16},\str{a}^{17}\}$,
and $I=\ints{0}{40}$. For this example we choose the parameters
independently of~\eqref{eq:scale}. We take $F=L=16$, $R=2$, and
abbreviate $u_{i,16}$ to $u_i$. The search in Fig.~\ref{fig:rank}
yields $(u_0,u_{16},u_{40})$. The last vertex of a chain, here
$u_{40}$, may have no outgoing edge.

\begin{figure}[htb]
\centering
\begin{tikzpicture}[>=Stealth,x=1.63cm,y=.69cm,font=\small,
 ordinary/.style={draw=slate!75,rounded corners=1.5pt,fill=white,minimum width=10mm,minimum height=6mm},
 aux/.style={ordinary,fill=teal!9,draw=teal,text=teal}]
\foreach \i/\j/\r in {0/0/0,2/16/1,4/32/2,5/36/2,6/40/2}{
  \node[ordinary] (p\i) at (\i,0) {$v_{\j}$};
  \node at (\i,-.93) {$\r$};
  \node at (\i,-1.62) {$\r$};}
\foreach \i/\j/\r/\a in {1/0/1/0,3/16/2/1,7/40/3/2}{
  \node[aux] (p\i) at (\i,0) {$u_{\j}$};
  \node at (\i,-.93) {$\r$};
  \node[text=teal] at (\i,-1.62) {$\mathbf{\a}$};}
\foreach \i/\j in {0/1,2/3,6/7}
  \draw[->,thick,teal] (p\i)--(p\j);
\foreach \i/\j in {1/2,3/4}
  \draw[->,thick,dashed,clay] (p\i)--(p\j);
\foreach \i/\j in {4/5,5/6}
  \draw[->,slate,thick] (p\i)--(p\j);
\draw[->,thick,slate] (7,.9)--(0,.9) node[midway,fill=white,inner sep=2pt]{Backward search};
\draw[black!22] (-.30,-.57)--(7.3,-.57);
\node[anchor=east] at (-.42,-.93) {Rank before};
\node[anchor=east] at (-.42,-1.62) {Rank after};
\end{tikzpicture}
\caption{One possible first search, from right to left. The edges
of $G_I$ point to the right. Only the three auxiliary vertices change rank.
The two dashed edges correspond to occurrences of $\str{a}^{16}$.
The path from $v_{32}$ through $v_{36}$ to $v_{40}$ illustrates
the shortcut in Section~\ref{sec:short}.}\label{fig:rank}
\end{figure}

Suppose that the next search starts at $u_{36}$, still of rank 3.
From $v_{36}$ we can go back to $v_{32}$. This time all three
predecessors of $v_{32}$, namely $v_{28}$, $u_{15}$ and $u_{16}$,
have rank 1. Hence the search fails at $v_{32}$ and we decrease
$b_{32}$ from 2 to 1. It follows from~\eqref{eq:rank} that $r(u_{32})$
falls from 3 to 2, while $u_{36}$ stays in $W$.

\paragraph{Number of searches.}
Every initial rank is at most $H/L=\rho$. Each failure decreases
$\sum_{j\in I}b_j\le H\rho$ and each success removes at least $R$
vertices from $W$. Thus there are $\soft(H\rho)$ searches and rank
changes per interval, and $\soft(n\rho)$ in total.
We keep a list for each rank to locate a vertex of maximum rank.
Updating the lists after each search takes $\soft(n\rho)$ total
time by Lemma~\ref{lem:local}.
\subsection{Following short edges}\label{sec:short}

A single search could follow as many as $H-1$ short edges.
To avoid this, we divide each interval into pieces of $\rho^2$
boundaries, possibly fewer in the last piece. Since $\rho^2<F$,
paths between boundary vertices in one piece use only short
edges. For each $v_j$ we list in increasing order all $i<j$
such that $v_i\to v_j$ is a short edge, or $i,j$ lie in one
piece and $v_i$ has a path to $v_j$. Each list has
$O(F)$ entries. After trie preprocessing, enumerating the short
edges and computing transitive closure in cubic time per piece
take $\soft(nF+n\rho^4)$ time in total.
Every entry satisfies $b_i\le b_j$. We move to the first $v_i$
in the list with $b_i=b_j$, if any. By~\eqref{eq:order}, every
vertex on a path from $v_i$ to $v_j$ then has rank $b_j$ and
none belongs to $W$. If no such entry exists, we look for a
long edge.

Recall that $b_i$ never increases. Once $b_i<b_j$ holds, we can
therefore skip this entry until $b_j$ decreases. We store a pointer
to the first entry that still needs to be examined. Initially it
points to the first entry. After each search of the list it points
to the entry found, or to the end of the list upon failure.
We reset the pointer to the beginning only when $b_j$ decreases.
Since this happens at most $\rho$ times per boundary, the total
time for skipping entries is $O(nF\rho)=O(nL)$. This explains
our choice of $F=L/\rho$.

A move from $v_j$ to $v_i$ in one piece is the last move
within that piece in the search. Otherwise an earlier vertex of
the same rank reaching $v_i$ would precede $i$ in the list of
$v_j$. Each backward step between pieces leads to an earlier piece. Thus we make
$O(H/\rho^2)$ moves along short edges per search and
$\soft(n\rho H/\rho^2)=\soft(nL)$ in total.
In Fig.~\ref{fig:rank}, take pieces of 16 boundaries, so the last
piece contains boundaries 32 through 40. The list of $v_{40}$ is
$(32,36)$. The first search goes directly to $v_{32}$, skipping
$v_{36}$. In the second search we skip $28$ in the list of
$v_{32}$ since $b_{28}=1<2=b_{32}$. The entry $28$ becomes
eligible again when $b_{32}$ decreases to 1.

\subsection{Counting predecessors for all intervals}\label{sec:allcounts}

If the list at $v_j$ yields no predecessor of rank $b_j$, it remains
to examine the long edges. For this purpose Section~\ref{sec:tables}
uses the following lemma $\soft(\rho^{10})$ times, once per group
and rank in each round. We allow polylogarithmic factors in the
term proportional to $nL$. For the term proportional to $M$ we
save an additional factor of $\rho^{1/3}$ to absorb them.

\begin{lemma}\label{lem:allcounts}
After the preprocessing of Lemma~\ref{lem:representation}, given
one bit at each vertex of all the graphs $G_I$, we can count, for
every $v_j$, the incoming long edges whose sources have bit 1 in
$\soft(nL/\rho^{10}+M/\rho^{31/3})$ total time.
\end{lemma}
\begin{proof}
Fix $F\le x<H$. For each application we use the given bits of the
sources as its input. Adding the outputs at each $v_j$ gives the
desired count for $D_x$, since each occurrence is represented
exactly once. There are $T=\soft(n/x)$ applications over all intervals
by Lemma~\ref{lem:representation}.

We take $s=L/\rho^{10}$. Since $H=L\rho$ and $L\ge\rho^{68}$,
we have $H^{13}/s^{16}=\rho^{173}/L^3\le1$.
Thus $x^{13/16}\le s\le F\le x$. By~\eqref{eq:group} of
Lemma~\ref{lem:group}, the cost is
$\soft(ns+(M/s)(H/s)^{13/3})$. Here $ns=nL/\rho^{10}$ and
\[
   \frac{M}{s}\left(\frac Hs\right)^{13/3}
   =\frac{M}{L}\rho^{10+11\cdot13/3}
   =\frac{M}{L}\rho^{173/3}\le\frac{M}{\rho^{31/3}}.
\]
Here we used $L\ge\rho^{68}$, where $68=(173+31)/3$. This explains
the choice in Section~\ref{sec:partition}. Summing over $O(\log M)$
classes proves the lemma.
\end{proof}

\subsection{Finding a predecessor along a long edge}\label{sec:tables}

Each successful query along a long edge moves the search backwards
by at least $F$ boundaries, and an unsuccessful query ends it.
Hence each of the $\soft(n\rho)$ searches makes at most $1+H/F$
such queries. Since $H/F=\rho^2$, we can afford $\soft(L/\rho^3)$
time per query.

We divide each interval into groups of $E=L/\rho^3$ boundaries,
possibly fewer in the last group. Let $g(y)$ be the group containing
the boundary of $y$, numbered from 1 in each interval. Each query
scans at most one group.

\paragraph{Counting predecessors by group and rank.}
To locate a group containing a suitable predecessor, we store for
each $v_j$, group $1\le a\le H/E$, and rank $0\le d\le\rho$
the following count. Let $r_0(y)$ denote the rank of $y$ when the
table is built.
\begin{equation}\label{eq:table}
 C(j,a,d)=\bigl|\{y\mid y\to v_j\text{ is a long edge},\
                         g(y)=a,\ r_0(y)=d\}\bigr|.
\end{equation}
For fixed $(a,d)$, assigning $\ind{g(y)=a\text{ and }r_0(y)=d}$
to $y$ gives all $C(j,a,d)$ by Lemma~\ref{lem:allcounts}. Since each
edge lies in one interval, we can reuse group numbers in other intervals.

If the ranks were unchanged, we could simply scan a group $a$ with
$C(j,a,b_j)>0$. However, a search may decrease several ranks
(Lemma~\ref{lem:local}). We therefore record each change from $h$ to $k$
at $y$ as $(y,h,k)$ in a list for its interval. For a query at $v_j$
let $c_a=C(j,a,b_j)$ for each $a$. For every record $(y,h,k)$ in this
interval with a long edge $y\to v_j$, we add $\ind{k=b_j}-\ind{h=b_j}$
to $c_{g(y)}$. Since the differences telescope even for repeated changes
at $y$, $c_a$ now counts the predecessors of rank $b_j$ along long edges
from group $a$. We scan any group with $c_a>0$ to find one.
If all counts are zero, no such predecessor exists.
\newpage

\begin{figure}[htb]
\centering
\begin{tikzpicture}[x=1.0cm,y=.52cm,font=\small]
\fill[teal!7] (1.52,3.48) rectangle (5.48,-.48);
\fill[clay!12] (-.61,2.51) rectangle (10.55,3.49);
\draw[teal,thin] (1.52,3.48) rectangle (5.48,-.48);
\draw[slate!40] (-.61,3.63)--(10.55,3.63);
\node[text=slate] at (0,4.22) {Source};
\node[text=teal] at (3.5,5.17) {Destination};
\foreach \i/\j in {2/32,3/33,4/34,5/35}
 \node at (\i,4.22) {$v_{\j}$};
\node[text=slate] at (7.27,5.17) {Rank};
\node at (6.52,4.22) {Before};
\node at (8.05,4.22) {After};
\foreach \y/\i/\a/\b/\c/\d/\r in {3/16/1/1/0/0/1,2/17/0/1/1/0/2,1/18/0/0/1/1/2,0/19/0/0/0/1/2}{
 \node at (0,\y) {$u_{\i}$};
 \node at (2,\y) {$\a$};\node at (3,\y) {$\b$};
 \node at (4,\y) {$\c$};\node at (5,\y) {$\d$};
 \node at (6.52,\y) {$2$};
 \node at (8.05,\y) {$\r$};}
\draw[->,>=Stealth,clay,thick] (6.82,3)--(7.73,3);
\draw[slate!40] (8.72,-.48)--(8.72,5.67);
\node[teal] at (9.68,5.17) {Reachable};
\node at (9.68,4.22) {$P[i]$};
\foreach \j/\a in {3/1,2/1,1/0,0/0}
   \node at (9.68,\j) {$\a$};
\node[anchor=east] at (1.22,-1.36) {Stored count};
\node[anchor=east] at (1.22,-2.37) {Current count};
\foreach \i/\a/\b in {2/1/0,3/2/1,4/2/2,5/2/2}{
 \node at (\i,-1.36) {$\a$};
 \node at (\i,-2.37) {$\b$};}
\draw[clay,rounded corners=1.3pt] (1.59,-2.85) rectangle (3.41,-1.88);
\node[anchor=west,text=clay] at (5.97,-1.84) {For rank $2$};
\end{tikzpicture}
\caption{The edges from $u_{16},\ldots,u_{19}$ to $v_{32},\ldots,v_{35}$
in the example of Fig.~\ref{fig:rank}. The last two rows count predecessors
of rank 2 in this group. The last column shows reachability for
comparison. It is not used in the search.}\label{fig:counts}
\end{figure}

\paragraph{Example continued.}
We take $E=4$ in the example of Fig.~\ref{fig:rank} and build the table
before the first search. Of the three rank changes, only the one at
$u_{16}$ affects the counts in Fig.~\ref{fig:counts}. Its row
$(1,1,0,0)$ no longer contributes to the counts for rank 2.
Thus $v_{32}$ loses its only predecessor of rank 2, whereas $v_{33}$
still has $u_{17}$. The vertex $u_{16}$ remains reachable since
$\str{a}^{16}\in D$.

\paragraph{Bounding the query time.}
Since $H/E=\rho^4\le E$, we can read one count per group in
$O(E)$ time. To limit the number of records we proceed in rounds,
rebuilding the table for all unfinished intervals together and
clearing their lists at the start of each round. Each interval runs its searches until it finishes or has
accumulated at least $E$ records at the end of a search. In the
latter case it waits for the next round. By Lemma~\ref{lem:local}, a
search appends records only in its last step. Thus every query
examines fewer than $E$ records.

Both correcting the counts and scanning a group require testing
for a long edge from a given vertex at boundary $i$ to $v_j$.
We discard pairs with $j-i<F$. The source must be $v_i$ if
$F\le j-i<L$, or $u_{i,x}$ if $L\le x\le j-i<2x$. Once we have
checked this, it suffices to test $\txt{i}{j}\in D$. From the deepest
node of the dictionary trie reached by $\txt{i}{n}$ (Appendix~\ref{app:strings}),
we find its ancestor at depth $j-i$, possibly the node itself,
in $O(\log M)$ time by the heavy path decomposition. Membership
holds iff this ancestor exists and is terminal. Hence a query takes
$\soft(E)$ time in all.

\begin{figure}[htb]
\centering
\begin{tikzpicture}[x=3.35cm,y=.63cm,font=\small]
\foreach \i/\l in {0/1,1/2,2/3}{
 \node[text=slate] at (\i,3.96) {Round $\l$};
 \node at (-.69,2-\i) {$I_{\l}$};}
\foreach \i/\j in {0/2,0/0,1/2}{
 \fill[teal!8,rounded corners=2pt] (\i-.465,\j-.404) rectangle (\i+.465,\j+.404);
 \node at (\i,\j) {Suspend};}
\foreach \i/\j in {0/1,1/0,2/2}{
 \fill[black!5,rounded corners=2pt] (\i-.465,\j-.404) rectangle (\i+.465,\j+.404);
 \node at (\i,\j) {Finish};}
\foreach \i/\j in {0/2,0/1,0/0,1/2,1/0,2/2}{
 \fill[teal] (\i-.463,\j-.375) rectangle (\i-.436,\j+.375);}
\foreach \i/\j in {1/1,2/0,2/1}
 \node[text=slate!70] at (\i,\j) {---};
\draw[slate!55] (-.47,2.63)--(2.47,2.63);
\node[anchor=east] at (-.54,3.16) {Tables for};
\node at (0,3.16) {$I_1, I_2, I_3$};
\node at (1,3.16) {$I_1, I_3$};
\node at (2,3.16) {$I_1$};
\end{tikzpicture}
\caption{Each column begins with one joint table construction.
An interval is suspended after accumulating at least $E$ rank changes.
The intervals $I_1,I_2,I_3$ require $3$, $1$ and $2$ tables, respectively,
giving three rounds in all.}\label{fig:rounds}
\end{figure}

\paragraph{Time for all searches.}
An interval continues to the next round only after at least $E$
rank changes. Since there are $\soft(H\rho)$ changes per interval,
the maximum number of rounds is
$\soft(1+H\rho/E)=\soft(\rho^5)$ (Fig.~\ref{fig:rounds}).
There are $O((H/E)\rho)=O(\rho^5)$ pairs $(a,d)$ per round.
By Lemma~\ref{lem:allcounts}, constructing all tables takes
\[
       \soft\left(\rho^{10}\left(\frac{nL}{\rho^{10}}+
                     \frac{M}{\rho^{31/3}}\right)\right)
       =\soft\left(nL+\frac{M}{\rho^{1/3}}\right)
       =O(M)+\soft(nL)
\]
time. Since $Z^{3265}\le Q<(2Z)^{3265}$ and $Q=\Theta(M^{1/3})$,
$\rho=Z^{48}$ grows as a positive power of $M$. Thus $1/\rho^{1/3}$
absorbs all logarithmic factors multiplying $M$.

It remains to account for the queries and the visits to auxiliary
vertices. Each search makes at most $1+H/F$ queries along long
edges and visits an auxiliary vertex only at the start or after
following a long edge backwards. Hence the total time is
\[
            \soft\bigl(n\rho(H/F)E\bigr)
              =\soft\bigl(n\rho\cdot\rho^2\cdot L/\rho^3\bigr)
              =\soft(nL).
\]
Together with Section~\ref{sec:short} and the time for the rank
updates and the tables, this proves Lemma~\ref{lem:ranks}.
Table~\ref{tab:time} summarizes the bounds.

\begin{table}[!htb]
\centering\small
\caption{Time to compute the chains and ranks after preprocessing.
Factors polynomial in $\log M$ are omitted. Here $H=L\rho$,
$F=L/\rho$, $E=L/\rho^3$, and $L\ge\rho^{68}$.}\label{tab:time}
\renewcommand{\arraystretch}{1.18}
\begin{tabular*}{\linewidth}{@{\extracolsep{\fill}}lll@{}}
\toprule
Operation & Total cost & Upper bound\\
\midrule
Updating ranks & $n\rho$ & $O(nL)$\\
Constructing the lists & $nF+n\rho^4$ & $O(nL)$\\
Scanning the lists & $n\rho F$ & $O(nL)$\\
Moving along short edges & $n\rho H/\rho^2$ & $O(nL)$\\
Constructing the tables & $\rho^{10}(nL/\rho^{10}+M/\rho^{31/3})$ & $O(nL+M/\rho^{1/3})$\\
Queries for long edges & $n\rho(H/F)E$ & $O(nL)$\\
\bottomrule
\end{tabular*}
\end{table}

\normalsize
\setlength{\intextsep}{11pt plus 2pt minus 2pt}
\section{Computing reachability for all prefixes}\label{sec:answers}

By Lemma~\ref{lem:ranks}, ranks are nondecreasing along edges.
Thus for edges between distinct ranks we know the bits of the
sources before processing the destination rank. Only for products
within a rank can some inputs still be unknown, and these must
come from vertices on chains. We now show how to use earlier
bits on the chains as described in Section~\ref{sec:idea}.

We process intervals from left to right. In each $G_I$ we initialize
$v_0$ if present and all vertices reported by Lemma~\ref{lem:cross}
to 1, and the others to 0. We \emph{propagate} a 1 along an edge
by assigning 1 to its destination. We \emph{finalize} a vertex by
fixing its current bit as its reachability value. Only after finalizing
all vertices of $G_I$ do we call $\Report$ for the blocks
assigned to $I$ in Lemma~\ref{lem:cross}.
\subsection{Processing the ranks in increasing order}\label{sec:divide}

For each correction we will enumerate outgoing edges within a rank.
To bound their lengths, we divide $I$ into subintervals of $G=H/R$
boundaries, possibly fewer in the last one, where $R$ is as in
Lemma~\ref{lem:ranks}. Let $l$ be the first boundary of $I$.
For a vertex $y$ at boundary $i$, we define its modified rank by
\begin{equation}\label{eq:shift}
       \widehat r(y)=r(y)+\left\lfloor\frac{i-l}{G}\right\rfloor .
\end{equation}
These ranks are below $2R$ and satisfy~\eqref{eq:order}.
Both summands are nondecreasing along edges. Hence endpoints of an
edge with equal modified ranks lie in one subinterval, so the edge
has length less than $G$. Hereafter, the rank of $y$ means $\widehat r(y)$.
\paragraph{Direct propagation.}
We store the edges $v_i\to u_{i,x}$ by source. For $x<L$ we use
the tries of Lemma~\ref{lem:block} to list all internal edges by
source in $O(nL)$ total time. We also store the edges of applications with
$K\le xL$ for $L\le x<H$. By Lemma~\ref{lem:representation} this
takes $\soft((n/x)(x+xL))=\soft(nL)$ time per such class. We
propagate along the stored edges when their sources are finalized.
In Fig.~\ref{fig:counts}, for example, $u_{16}$ propagates a 1
to both $v_{32}$ and $v_{33}$.

\paragraph{Edges between distinct ranks.}
Consider the complete binary tree on the ranks with root $[0,2R)$
and leaves $[r,r+1)$ for $0\le r<2R$. For each remaining edge between
distinct ranks, there is a unique node whose left child contains
the source rank and whose right child contains the destination rank,
namely the lowest common ancestor of the two leaves (Fig.~\ref{fig:tree}).
Thus at each internal node we restrict each remaining application to
rows in the left child and columns in the right child. By evaluating
these products after processing the left child and before processing
the right child, we ensure that all their inputs are known.
\begin{figure}[htb]
\centering
\begin{tikzpicture}[x=.515cm,y=.485cm,font=\small,
 rn/.style={fill=white,inner sep=1.5pt,rounded corners=1.3pt,draw=slate!60},
 hot/.style={rn,draw=teal,fill=teal!10},
 warm/.style={rn,draw=clay,fill=clay!9}]
\begin{scope}
\fill[teal!11] (4,4) rectangle (8,8);
\fill[slate!16] (2,6) rectangle (4,8);
\fill[slate!16] (6,2) rectangle (8,4);
\foreach \i in {0,2,4,6}
  \fill[clay!13] (\i+1,7-\i) rectangle (\i+2,8-\i);
\foreach \i in {0,...,7}{
  \fill[black!10] (\i,7-\i) rectangle (\i+1,8-\i);
  \node[font=\footnotesize] at (\i+.5,8.57) {$\i$};
  \node[font=\footnotesize] at (-.57,7.5-\i) {$\i$};}
\draw[step=1,thin,black!16] (0,0) grid (8,8);
\draw[slate,thin] (2,6) rectangle (4,8);
\draw[slate,thin] (6,2) rectangle (8,4);
\draw[teal,thick] (4,4) rectangle (8,8);
\draw[clay,thick] (3,5) rectangle (4,6);
\fill[teal] (5.5,5.5) circle[radius=2.6pt];
\fill[clay] (3.5,5.5) circle[radius=2.6pt];
\node at (4,9.53) {Destination rank};
\node[rotate=90] at (-1.52,4) {Source rank};
\end{scope}
\begin{scope}[shift={(10.65,0)}]
\foreach \i in {0,1,2,3}{
 \draw[slate!70] (4*\i+1,3.3)--(4*\i,1.25);
 \draw[slate!70] (4*\i+1,3.3)--(4*\i+2,1.25);}
\foreach \i in {0,1}{
 \draw[slate!70] (8*\i+3,5.7)--(8*\i+1,3.3);
 \draw[slate!70] (8*\i+3,5.7)--(8*\i+5,3.3);}
\draw[slate!70] (3,5.7)--(7,8.1)--(11,5.7);
\node[hot] at (7,8.1) {$[0,8)$};
\node[font=\footnotesize,teal] at (7,9.53) {Ranks $2\to 5$};
\node[rn] at (3,5.7) {$[0,4)$};
\node[rn] at (11,5.7) {$[4,8)$};
\foreach \i/\j/\k in {0/0/2,2/4/6,3/6/8}
 \node[rn] at (4*\i+1,3.3) {$[\j,\k)$};
\node[warm] at (5,3.3) {$[2,4)$};
\draw[clay,thin] (5,3.83)--(5,4.12)--(5.90,4.12);
\node[font=\footnotesize,clay,fill=white,inner sep=1pt] at (6.50,4.54) {Ranks $2\to 3$};
\foreach \i in {0,...,7} \node[rn] at (2*\i,1.25) {$\i$};
\end{scope}
\end{tikzpicture}
\caption{The rank tree for $2R=8$. Each shaded rectangle above the
diagonal on the left corresponds to one internal node on the
right. The two dots mark edges with source rank 2. We process
$2\to3$ at $[2,4)$ before $2\to5$ at $[0,8)$. Diagonal cells
correspond to leaves.}\label{fig:tree}
\end{figure}

\paragraph{Edges within a rank.}
At a leaf we restrict both rows and columns to its rank. By
\eqref{eq:shift} we can omit all classes with $x\ge G$.
We scan $I$ in increasing boundary order, finalizing vertices
of this rank with $v_i$ preceding $u_{i,x}$.
Each $u_{i,x}\in W$ already has its correct bit since its only
predecessor $v_i$ has lower rank. Thus only rows on chains may
have unknown inputs.
\subsection{Batching the products}\label{sec:cases}

Before traversing the tree we determine all row and column
restrictions. For a fixed application for $D_x$, let $U$ and
$V$ be the sets of rows and columns selected at a node.
At any given depth, the row sets are pairwise disjoint, as are
the column sets (Fig.~\ref{fig:tree}). Summing over the nodes at
this depth, we have
\begin{equation}\label{eq:disjoint}
                  \sum |U|=O(x),\qquad \sum |V|=O(x).
\end{equation}
By the second sum, inspecting all pairs in $U\times V$ whenever
$|U|<L$ and storing the edges by source for direct propagation takes
$\soft(xL)$ time per application and $\soft(nL)$ time in all.
By the first sum, each application contributes a product at only
$O(x/L)$ nodes at this depth.

To exploit the chain order at a leaf, we sort the remaining products
for each interval, node, and class $D_x$ by starting block, breaking
ties arbitrarily. We group consecutive products into \emph{batches}
of size $B\ge1$ (chosen in Section~\ref{sec:total}). The last batch may be smaller.
Products from one block may occur in different batches.
Within each batch we group the products by matrix as in
Lemma~\ref{lem:group}. We \emph{evaluate} a batch by computing its
products and propagating a 1 to each destination with positive output.
At a leaf we do so just before scanning the first block of the batch.

\subsection{Using the chains}\label{sec:predict}

Fix a chain and a class $D_x$. Let $y_1,\ldots,y_m$ be the distinct
vertices of the chain occurring as rows of batched products for $D_x$
at leaves, in chain order. We use this single sequence over all ranks.
In particular, we do not restart the numbering at each leaf.
Let $a_i$ be the reachability bit of $y_i$, with $a_i=0$ for $i\le 0$.

Observe that $a_1,\ldots,a_m$ is nondecreasing. Hence, if we
use $a_{i-B}$ in place of $a_i$, we can miss only the first $B$
ones in the entire sequence. For $i\le B$ we use 0 by convention,
and for $i>B$ we use the finalized bit of $y_{i-B}$. Rows from $W$
use their known bits.

\newpage
Suppose that we used 0 for $y_i$ and its bit is 1 when finalized.
It suffices to propagate a 1 along all its outgoing edges within
the rank. Algorithm~\ref{alg:reach} makes this \emph{correction}
once per vertex, even if its row occurs in several products
(Fig.~\ref{fig:corrections}). It remains to show that $a_{i-B}$ is
known when the batch is evaluated.

\begin{figure}[htb]
\centering
\begin{tikzpicture}[x=1.21cm,y=.55cm,font=\small,>=Stealth]
\foreach \i/\j/\z/\b/\a in {0/1/1/0/0,1/2/3/0/0,2/3/5/1/0,3/3/5/1/0,4/4/7/1/0,5/5/9/1/0,6/6/11/1/1,7/7/13/1/1}{
  \node[text=slate] at (\i,3.35) {$\z$};
  \node[draw=slate!55,fill=slate!5,minimum width=9mm,minimum height=5mm,
      rounded corners=1.5pt] at (\i,2.35) {$y_{\j}$};
  \node at (\i,1.28) {$\a$};
  \node at (\i,.42) {$\b$};}
\foreach \i/\j/\k in {0/2/1,3/5/2,6/7/3}{
  \draw[teal,thick] (\i-.43,3.94)--(\i-.43,4.18)--(\j+.43,4.18)--(\j+.43,3.94);
  \node[text=teal] at ({(\i+\j)/2},4.70) {Batch \k};}
\foreach \i/\j in {2/3,4/4,5/5}{
  \draw[clay,thick,rounded corners=2.5pt] (\i-.33,0) rectangle (\j+.33,1.70);}
\node[anchor=east,text=slate] at (-.55,3.35) {Starting block};
\node[anchor=east] at (-.55,2.35) {Vertex on the chain};
\node[anchor=east] at (-.55,1.28) {Input $a_{i-B}$};
\node[anchor=east] at (-.55,.42) {Value $a_i$};
\end{tikzpicture}
\caption{Eight products at a leaf for $B=3$, one per column.
Batch 2 is computed just before block 5, by which time the input
$a_2$ for $y_5$ is known from block 3. Both products using $y_3$
use $a_0=0$. The four boxed discrepancies require only three
corrections, at $y_3,y_4,y_5$.}\label{fig:corrections}
\end{figure}

\begin{algorithm}[!ht]
\caption{Computing $P[0],\ldots,P[n]$ by traversing the rank tree of each interval.
For a fixed chain and class, all rows for the same vertex have the same index $i$,
even across batches.}
\label{alg:reach}
\small
\setcounter{algline}{0}
\newcommand{\step}[2][]{\refstepcounter{algline}#1\textcolor{slate}{\footnotesize\arabic{algline}}&
  \hspace*{#2em}}
\begin{tabular*}{\linewidth}{@{\hspace{.4em}}r@{\hspace{1em}}l@{\extracolsep{\fill}}l@{}}
\toprule
\step{0}\textbf{for each} interval $I$ from left to right \textbf{do}\\
\step{1.4}Initialize the bits in $G_I$ and prepare the stored edges and batches.\\
\step{1.4}$\textsc{Visit}(I,[0,2R))$\\
\step{1.4}Run $\Report$ as in Lemma~\ref{lem:cross} and mark the returned $j>\max I$.\\
\addlinespace[.5em]
\step{0}\textbf{procedure} $\textsc{Visit}(I,[r,s))$\\
\step{1.4}\textbf{if} $s-r>1$ \textbf{then}\\
\step{2.8}$h\gets(r+s)/2$\\
\step{2.8}$\textsc{Visit}(I,[r,h))$\\
\step[\label{line:between}]{2.8}Evaluate the batches from $[r,h)$ to $[h,s)$ using the finalized bits.\\
\step{2.8}$\textsc{Visit}(I,[h,s))$\\
\step{2.8}\textbf{return}\\
\addlinespace[.3em]
\step[\label{line:scan}]{1.4}\textbf{for each} boundary $j$ of $I$ in increasing order \textbf{do}\\
\step[\label{line:start}]{2.8}\textbf{for each} batch at this leaf whose first block begins at $j$ \textbf{do}\\
\step[\label{line:within}]{4.2}Evaluate it using $a_{i-B}$ for each $y_i$ and the known bits for rows in $W$.\\
\step{2.8}\textbf{for each} vertex $y$ of rank $r$ at $j$, with $v_j$ first if present, \textbf{do}\\
\step{4.2}Finalize $y$ and, if $y=v_j$, record its bit as $P[j]$.\\
\step{4.2}\textbf{if} the bit of $y$ is 1 \textbf{then}\\
\step[\label{line:stored}]{5.6}Propagate 1 along all stored outgoing edges of $y$.\\
\step{5.6}\textbf{if} $y$ occurs as a row $y_i$ at this leaf and $a_{i-B}=0$ \textbf{then}\\
\step[\label{line:repair}]{7}Propagate 1 along all edges from $y$ to vertices of rank $r$.\\
\bottomrule
\end{tabular*}
\end{algorithm}

\begin{lemma}\label{lem:correctcount}
For $B<i\le m$, $y_{i-B}$ is finalized before we evaluate any batch
at a leaf that uses $y_i$. Moreover, $a_{i-B}\ne a_i$ for at most $B$ indices $i\in\ints{1}{m}$.
\end{lemma}
\begin{proof}
Suppose $i>B$. If $y_{i-B}$ has lower rank than $y_i$, it has
already been finalized. Otherwise $y_{i-B},\ldots,y_i$ all have
the same rank by~\eqref{eq:order}. They occupy $B+1$ distinct
starting blocks by Section~\ref{sec:graph}. Each block contributes
a product at this leaf. A batch using $y_i$ that started at or
before the block of $y_{i-B}$ would contain a product from each
of the $B+1$ blocks, since the products are consecutive in block
order. This contradicts the batch size.
Thus $y_{i-B}$ is finalized before the batch is computed.

Since the vertices lie on a directed path, $a_{i-B}\le a_i$.
Hence the number of indices at which the two values differ is
\[
       \sum_{i=1}^m (a_i-a_{i-B})
           =\sum_{i=\max\{1,m-B+1\}}^m a_i\le B.\qedhere
\]
\end{proof}

\newpage
\begin{lemma}\label{lem:correct}
Each vertex has its reachability value when finalized.
\end{lemma}
\begin{proof}
We proceed by induction on the order of finalization in
Algorithm~\ref{alg:reach}. Lemma~\ref{lem:cross} handles edges from earlier intervals. By induction, a 1 from a finalized source
or from a vertex in $W$ at its leaf is valid. If line~\ref{line:within}
uses 1 for $y_i$, then $i>B$ and $y_{i-B}$ was finalized earlier
by Lemma~\ref{lem:correctcount}. Thus $y_{i-B}$ is reachable,
and the chain gives a path from $y_{i-B}$ to $y_i$.
Hence only reachable vertices receive a 1.

Conversely, consider an edge from a reachable source. For an edge
handled by line~\ref{line:between} or~\ref{line:stored}, the 1 reaches
the destination before it is finalized. At a leaf,
line~\ref{line:within} evaluates the batch before scanning the starting
block. The destination lies strictly to the right of this block.
Thus, even if the batch used 0 for the source, line~\ref{line:repair}
supplies the missing 1 before the destination is finalized.
\end{proof}

\paragraph{Time for corrections.}
By Lemmas~\ref{lem:correctcount} and~\ref{lem:correct}, line~\ref{line:repair}
is executed once for each $y_i$ with $a_i-a_{i-B}=1$, hence at
most $B$ times per chain and class over all ranks. Each such
$y_i=u_{j,x}$ satisfies $x<G$ since we omitted leaf products for
$x\ge G$. Using the trie for $D_x$ we enumerate all occurrences
starting at $j$ in $O(x)$ time, as there is at most one per length.
We retain only destinations in the same interval and of the same
rank. Sending a 1 again is harmless. With $\soft(n/R)$ chains and
$O(\log M)$ classes, the total time for corrections is
\begin{equation}\label{eq:repairs}
                \soft\bigl((n/R)BG\bigr).
\end{equation}

\subsection{Time for the batched products}\label{sec:total}

For a fixed class $D_x$ and depth of the rank tree, let $t$ denote
the size of a batch. By~\eqref{eq:disjoint}, each of the
$\soft(n/x)$ applications contributes $O(x/L)$ products, so
$\sum t=\soft(n/L)$ over all batches at this depth for $D_x$.
With $s=L$ the term
$xLt$ in~\eqref{eq:group} would sum to $\soft(nx)$. Since $K>xL$ for
each remaining matrix and $x^{13/16}\le H^{13/16}\le L\le x$, we use
\eqref{eq:dense} of Lemma~\ref{lem:group} with $s=L$ to obtain a time
bound per batch of
\[
             \soft\left(x^{29/16}t+\frac ML t^{13/16}\right).
\]
Since $H^{29}/L^{32}=\rho^{29}/L^3\le1$, we have $x^{29/16}\le L^2$.
Thus the first term sums to $\soft(nL)$.

For a full batch we have $t^{13/16}=t/B^{3/16}$. Each node in each
interval has at most one batch with $t<B$. There are $O(nR/H)$
such batches, since there are $O(R)$ nodes at this depth per
interval. Thus the second term sums to
\begin{equation}\label{eq:sum}
       \soft\left(\frac ML\left(\frac{n}{LB^{3/16}}
                          +\frac{nR}{H}B^{13/16}\right)\right).
\end{equation}
There are $O(\log M)$ depths and $O(\log M)$ classes.

\paragraph{Scheduling the products.}
Selecting rows and columns takes $O(x)$ time per application and node,
or $\soft(nR)$ in all, including the scans in line~\ref{line:scan}. In each
interval we sort products at each node by class and starting block
and store each batch at the start of its first block (line~\ref{line:start}).
Sorting rows by chain, class, and position gives the distinct $y_i$
and pointers to $y_{i-B}$ for $i>B$. Sorting takes $\soft(nR)$ time
since there are $\soft(nR)$ records overall and polynomially many
in $M$ per interval. Edges stored by source need no sorting.

\newpage
\paragraph{Choice of parameters.}
Larger batches reduce the cost per product in a full batch but
increase the number of possible corrections. Shorter subintervals
make each correction cheaper but allow more ranks and hence more
incomplete batches.

Consider the two terms of~\eqref{eq:sum} and the bound in
\eqref{eq:repairs}. Since $M=\Theta(Q^3)$, $L=Q/Z$ and $R=H/G$,
their sum divided by $nQ$ is bounded by
\[
    \soft\left(
    \underbrace{\frac{Z^2}{B^{3/16}}}_{\text{full batches}}
    +\underbrace{\frac{QZ B^{13/16}}{G}}_{\text{incomplete batches}}
    +\underbrace{\frac{BG^2}{QH}}_{\text{corrections}}
    \right).
\]
We choose the parameters so that each term equals $1/Z=L/Q$. The first term
gives $B=Z^{16}$. The ratio of the second term to the first is
$QB/(ZG)=LB/G$, so we take $G=LB$. The third term then equals
$1/Z$ precisely when $H=BG^2/L=LB^3$. Thus
\[
   G=LB=QZ^{15},\qquad H=LB^3=QZ^{47},\qquad R=H/G=B^2=Z^{32}\le\rho.
\]
This explains our choice of $H$ in~\eqref{eq:scale}.
The total time for all batches and corrections is
$\soft(nQ/Z)=\soft(nL)$.

\begin{table}[!ht]
\centering
\caption{Parameters for Theorem~\ref{thm:main}. In the first three rows we divide
the bounds for full batches, incomplete batches, and corrections
(Section~\ref{sec:total}) by $nQ$ and omit logarithmic factors.}\label{tab:exponents}
\small
\renewcommand{\arraystretch}{1.2}
\begin{tabular*}{\linewidth}{@{\extracolsep{\fill}}lll@{}}
\toprule
Quantity & Value or condition & Justification\\
\midrule
Batch size & $B=Z^{16}$ & $Z^2/B^{3/16}=1/Z$.\\
Subinterval size & $G=LB$ & $QZB^{13/16}/G=Z^2/B^{3/16}$.\\
Interval size & $H=LB^3$ & $BG^2/(QH)=L/Q=1/Z$.\\
Rank bound & $R=B^2$ & $H/G=B^2\le \rho=H/L=B^3=Z^{48}$.\\
\midrule
Predecessor counts & $s=L/\rho^{10}$ & $H/s=\rho^{11}$ and $ns=nL/\rho^{10}$.\\
 & $L\ge\rho^{68}$ & $\rho^{10}(M/s)(H/s)^{13/3}=M\rho^{203/3}/L\le M/\rho^{1/3}$.\\
\midrule
Choice of $Z$ & $Z^{3265}\le Q$ & $Q/Z\ge (Z^{48})^{68}$ gives $3265=48\cdot68+1$.\\
Exponent in $L$ & $1/3-1/9795$ & $Q=\Theta(M^{1/3})$ and $9795=3\cdot3265$.\\
Choice of $\eps$ & $\eps=1/10\,000$ & Any fixed $0<\eps<1/9795$ suffices (Section~\ref{sec:finish}).\\
\bottomrule
\end{tabular*}
\end{table}

\subsection{Proof of Theorem~\ref{thm:main}}\label{sec:finish}

By Lemma~\ref{lem:correct}, we obtain $P[j]$ for every $0\le j\le n$.
The preprocessing in Lemma~\ref{lem:representation} and
Appendix~\ref{app:strings} takes $O(M)+\soft(n)$ time.
By Lemma~\ref{lem:cross}, the calls to $\Report$ for crossing edges
take $O(M+nQ/Z^{47/5})=O(M+nL)$ time, since $L=Q/Z$.
Lemma~\ref{lem:ranks} and
Sections~\ref{sec:divide}--\ref{sec:total} give $O(M)+\soft(nL)$
total time for the internal edges, including all corrections.

We recover a decomposition, when one exists, in $O(M+n\log M)$
time by the procedure of Section~\ref{sec:simple}.

By the choice of $Z$ in Section~\ref{sec:interval},
$Z^{3265}\le Q<(2Z)^{3265}$. Since $Q=\Theta(M^{1/3})$ and
$3\cdot3265=9795$, we obtain
\[
        Z=\Theta(M^{1/9795}),\qquad
        L=Q/Z=\Theta(M^{1/3-1/9795}).
\]
All operations are deterministic. For any fixed $0<\eps<1/9795$,
every polynomial in $\log M$ is $O(M^{1/9795-\eps})$. Hence
$\soft(nL)=O(nM^{1/3-\eps})$, proving Theorem~\ref{thm:main} for
every such $\eps$. In particular, we may take $\eps=1/10\,000$.

\par\endgroup
\clearpage
\begingroup
\linespread{0.95}\selectfont
\setlength{\abovedisplayskip}{4pt plus 1pt minus 2pt}
\setlength{\belowdisplayskip}{4pt plus 1pt minus 2pt}
\section{An implication for NFA acceptance}\label{sec:nfa}

Jin's randomized algorithm~\cite[Section~2]{Jin} computes the reachable
states of an NFA after every input prefix. We obtain a deterministic
bound by modifying the reduction of Bringmann et al.~\cite[proof of
Theorem~4.1]{BGKL}. Theorem~\ref{thm:main} gives all prefix values in
one Word Break instance, handling all target states at once.

\begin{corollary}\label{cor:nfa}
Given an $h$-state NFA over a constant-size alphabet without
$\epsilon$-transitions and with a single initial state, and a
string of length $\ell$, we can compute
the set of reachable states after each prefix of the string
deterministically in $O(h^3+\ell h^{2-3\eps})$ time, where $\eps$
is as in Theorem~\ref{thm:main}.
\end{corollary}
\begin{proof}
We number the states from 1 to $h$, let $s$ be the initial state,
and let $\mathtt{0}$ be a new character. For an input
$a_1\cdots a_\ell$, we construct
\[
 S=\mathtt{0}^s a_1\mathtt{0}^h a_2\mathtt{0}^h\cdots
              a_\ell\mathtt{0}^h,\qquad
 D=\{\mathtt{0}^u a\mathtt{0}^{h-v}\mid
                   u\xrightarrow{a}v\text{ is a transition}\}.
\]
For $v=h$, the suffix $\mathtt{0}^{h-v}$ of the dictionary word is empty.
In the reduction for a single target state $v$, the last block
of zeros has length $h-v$. Here we use $h$ zeros.
The cases $\ell=0$ and $D=\emptyset$ are immediate.
Otherwise, for $1\le i\le\ell$ and $1\le v\le h$, we have
\[
 P[s+i(h+1)-v]=1\quad\Longleftrightarrow\quad
 v\text{ is reachable after reading }a_1\cdots a_i.
\]
Indeed, every dictionary word contains exactly one input character.
The first word must start with $s$ zeros. A word whose transition
ends at $v$ consumes $h-v$ zeros after $a_i$, leaving $v$ zeros
for the next word. This proves the equivalence by induction.
The reachable subset for the empty prefix is $\{s\}$.
There are $O(h^2)$ distinct transitions since the alphabet has
constant size. Hence $n=O(\ell h)$ and $M=O(h^3)$.
Applying Theorem~\ref{thm:main} takes
$O(h^3+\ell h(h^3)^{1/3-\eps})$ time. The reachable subsets can
then be obtained from $P$ in $O(\ell h)$ time.
\end{proof}

For $\ell\ge h^{1+\delta}$ with a fixed $\delta>0$, the bound
is $O(\ell h^{2-\min\{\delta,3\eps\}})$.
When $\ell=h$ the dictionary itself can have total length
$\Theta(h^3)$. Thus this consequence does not give a subcubic
bound in the balanced case.

\section{Concluding remarks}\label{sec:conclusion}

We have presented a simple deterministic $O(M+nM^{1/3})$-time
algorithm for Word Break that uses neither matrix multiplication
nor the FFT. We then showed that the same procedure for blocks
of starting boundaries suffices to handle all occurrences crossing
interval boundaries. By applying fast matrix multiplication to
occurrences within each interval, we obtained a deterministic
$O(M+nM^{1/3-\eps})$-time algorithm for some constant $\eps>0$.

A key observation is that the reachable vertices on each chain form
a suffix of the chain. Hence, substituting an earlier bit on the chain
for an unknown input can only underestimate its value. For a batch
size of $B$, we showed that at most $B$ corrections per chain and
length class suffice over all batches. In addition, since our algorithm
tests membership in $D^*$ for all prefixes of $S$, a single instance
of Word Break suffices to compute the reachable states of an NFA
after each input prefix deterministically (Corollary~\ref{cor:nfa}).

Our algorithm uses matrix multiplication both to count predecessors
by rank and to propagate Boolean values. For the former, we compute
counts for all ranks, although a search at $v_j$ needs only rank $b_j$. Can we exploit this
restriction to obtain a larger improvement in the exponent?

Chan and He~\cite{CH} showed how to compute the minimum number
of dictionary words needed to form a string in
$\soft(M+nM^{1/3})$ time. Can we improve the exponent $1/3$ for this problem as well?
In this setting the reachable vertices still form a suffix of
each chain, but the minimum number of words need not be monotone.
For example, let $k\ge1$ be an integer, $D=\{\str{a}^k,\str{a}^{3k}\}$ and
$S=\str{a}^{6k}$. Along the path using six copies of $\str{a}^k$,
the minimum numbers of words for the successive prefixes are
$0,1,2,1,2,3,2$. Bounding the number of corrections in this case remains open.

\clearpage
\paragraph{Use of generative AI.}
The author determined the research direction. Through extensive
discussions with the author, OpenAI's ChatGPT devised the algorithm
and developed the proofs. ChatGPT was also used to draft and revise
the manuscript, check examples, and formalize proofs in Lean~4.
For the algorithms in Theorems~\ref{thm:main} and~\ref{thm:simple}
and Appendix~\ref{app:log}, the correctness of prefix membership
testing and decomposition recovery was formally verified in Lean~4.
The corresponding time bounds were also verified under an abstract
cost model. The formalization does not cover the full implementation
on the word RAM.
The author takes
full responsibility for the content of this paper.

\par\endgroup

\clearpage
\appendix
\section{Linear preprocessing of the dictionary}\label{app:strings}

We give the details needed to keep the additive term in $M$
linear even for integer alphabets. These operations can be done
offline, since both $S$ and $D$ are given at the beginning.

\paragraph{Trie queries for all text suffixes.}
Suppose that we are given a collection of words of total length $m$
and a text $T$ of length $n'$. We construct the suffix tree of
the concatenation of the words and $T$, each followed by a distinct
delimiter outside the alphabet. We mark the leaves corresponding to
the beginnings of the words. For each such leaf we mark the locus
at the depth equal to the word length as a terminal. If the locus
is inside an edge, this is the last edge leading to the leaf, since
the next character is a unique delimiter. In this case we make the
terminal explicit.

The union of the paths from the root to the terminals can be
identified by one bottom-up traversal. Expanding just these paths to
single-character edges gives the trie, which has at most $m+1$ nodes.
In a depth-first traversal of the entire tree, we keep track of the
deepest trie node and the last terminal on the current path.
At each leaf corresponding to a suffix of $T$ we thus obtain the
two nodes required in Section~\ref{sec:pre}. For each terminal we
also record its nearest proper terminal ancestor, if any. Following
these pointers enumerates the matching words in decreasing order
of length in constant time per word after the first lookup.

To enumerate words in increasing order of length, we retain the root
and terminals and use the nearest proper terminal ancestors as
parents, attaching a terminal to the root if it has no such ancestor.
The heavy path decomposition of this tree gives the path to any
terminal as $O(\log m)$ array intervals in the same time. Reading
the intervals in root-to-terminal order gives the first $k$ matching
words in $O(\log m+k)$ time, also when we stop before visiting the
remaining ancestors.

\paragraph{Integer alphabets.}
We use Farach's linear-time construction of suffix trees for
integer alphabets~\cite{Farach}. Whenever several trees are needed
in one stage, we radix sort all pairs consisting of a tree identifier
and a character, and replace the characters in each tree by their
ranks within that tree. Delimiters receive separate ranks. The
integers occupy a constant number of words, and radix $\Theta(n+M)$
gives a constant number of passes. The total time of a stage is
linear in the combined input length plus $O(n+M)$.

For each length class we store the deepest trie node reached by
each text suffix and a pointer to its deepest terminal ancestor,
if any. We enumerate matching words only when needed and charge
the reporting time to the corresponding step of the algorithm.
For recovering a decomposition we use the reversed text and the
trie of all reversed dictionary words. For
Lemma~\ref{lem:cut} we use one tree per length class to group
candidates. Once the cuts are known we compute the two trie
queries of Section~\ref{sec:cut} at all boundaries, reversing
the text on the left. For Sections~\ref{sec:block} and~\ref{sec:periodic} all doubled
periods can be processed together in one stage, and the resulting
representatives can be grouped in the next stage by identifying
their trie nodes.

The number of stages is constant. In each stage the dictionary
contributes $O(M)$ characters in total, and the text contributes
$O(n)$ characters per length class. In particular the aligned
substrings used in each class have total length $O(n)$.
Thus these operations take $O(M+n\log M)$ time.
\clearpage
\begingroup
\linespread{0.97}\selectfont
\setlength{\abovedisplayskip}{5pt plus 2pt minus 2pt}
\setlength{\belowdisplayskip}{5pt plus 2pt minus 2pt}
\section{A logarithmic improvement without matrix multiplication or the FFT}\label{app:log}

We improve the time bound of Theorem~\ref{thm:simple} to
$O(M+nM^{1/3}/\log^{2/3} M)$ by packing the bits for short words
and the sets used in Section~\ref{sec:block} for long words.
Let $\beta$ be the largest power of two at most $(\log M)/4$.
We pack $\beta=\Theta(\log M)$ bits into one machine word.
For a power of two $T\ge2$, we call a word short if its length is
less than $T$ and long otherwise.

\subsection{Testing short words}\label{app:masks}

Suppose that we have computed $P[0],\ldots,P[j-1]$.
A dictionary word of length $d<T$ ending at $j$ can be the last
word of a decomposition of $\txt{0}{j}$ iff $P[j-d]=1$.
Let $u$ be the longest short word in $D$ ending at $j$, if any.
Observe that every other short word in $D$ ending at $j$ is a
suffix of $u$. Thus we can test all these lengths using the two
bit vectors
\[
 B_u[d]=\ind{u(|u|-d,|u|]\in D}\quad(1\le d\le |u|),
 \qquad R_j[d]=P[j-d]\quad(1\le d<T),
\]
where $B_u$ is padded with zeros up to length $T-1$ and $P[i]=0$
for $i<0$. Bit $d$ of their bitwise AND is 1 iff $j-d$ is a reachable
predecessor via a short word of length $d$. If $u$ does not exist,
we skip the test.

For example, let $S=\str{cab}$ and
$D=\{\str{ca},\str{ab},\str{b}\}$, with $T>2$.
At $j=3$ the longest match $\str{ab}$ starts at the unreachable
boundary 1. Bit 1 of both vectors is set, since $\str{b}$ is a
suffix of $\str{ab}$ and $P[2]=1$.

The proper suffixes of $u$ in $D$ correspond to the proper terminal
ancestors of $\rev{u}$ in the trie of the reversed short words.
Hence we can compute all the vectors $B_u$ in a top-down traversal.
At $\rev{u}$ we copy the vector of its nearest proper terminal
ancestor, or start with an empty vector if there is none.
We extend the vector with zeros and set bit $|u|$ to 1.
Storing only the first $|u|$ bits of each vector takes $O(M)$ time
and space in total. For each $j$, the preprocessing in
Appendix~\ref{app:strings} gives the terminal for $\rev{u}$, if any.
To obtain $R_{j+1}$ we shift $R_j$ by one position
towards larger indices and insert $P[j]$ at index 1. The test
and update take $O(1+T/\beta)$ time per boundary.

\subsection{Packing the inputs to the sumsets}

Let $X$ be the smallest power of two at least $(M\beta)^{1/3}$.
We use the test of Appendix~\ref{app:masks} with $T=X$ in
$O(M+nX/\beta)$ time. We scan the boundaries as in
Section~\ref{sec:simple}, calling $\Report$ only for
$x\ge X$. We set $P[j]=1$ for $j>0$ iff $j$ is marked or the
short-word test succeeds. We initialize $R_1$ with only bit 1 set.

For $x\ge X$ consider a block starting at $z$ for which
Section~\ref{sec:block} finds a list of words with a short period. Recall that
$V=\txt{z+x/2}{z+x}$, $k=|D_x|$, $p=\per(V)\le x/16$, and $r=x/p$. We group the output bits by
$(j-z)\bmod p$, shifting the sum index by $\lfloor(a+b)/p\rfloor$
to account for the carry. Constructing the vectors for the $A_a$
and reading all output bits still takes $O(x)$ time per block.
We use the following three methods for the sets $B_{a,b}$.

\begin{enumerate}
\item For each stored pair, the phase determines $a$ and the length
determines $b,s$. We shift the packed vector for $A_a$ by $s$ and the
carry, and OR it into the corresponding output vector. This takes
$O(k+kr/\beta)$ time and uses no array indexed by pairs of residues.
\item For $r\ge\beta$, we split both inputs of each sumset into chunks
of $\beta$ bits. For each pair of chunks, we look up their sumset in
a table and OR its at most $2\beta$ bits into the output at the
appropriate offset. A single table for all classes and blocks takes
$O(2^{2\beta}\beta^2)=O(M)$ time to construct by enumeration.
The time per block for all $p^2$ pairs is
$O(p^2(r/\beta)^2)=O(x^2/\beta^2)$.
\item For $r\ge\beta$, Lemma~\ref{lem:sumset} computes all $p^2$
sumsets in $O(p^2r^{4/3})=O(x^2/r^{2/3})$ time, including the
time to inspect their outputs.
\end{enumerate}

For the last two methods the packed vectors for $B_{a,b}$ take
$O(p^2r/\beta+k)$ time to initialize and fill, covered by the
respective bounds plus $O(k)$. We choose the method with the
smallest applicable bound. If $r<\beta$, the first method takes
$O(k)$ time and we need no array of $p^2$ vectors.
Thus the total time per block is
\[
 O\left(x+k+\min\left\{\frac{x^2}{\beta^2},
                           \frac{kr}{\beta},\frac{x^2}{r^{2/3}}
                   \right\}\right).
\]

\paragraph{Summing over the classes.}
The period may differ from block to block. Dividing by $x$ and
using $k\le M/x$, we bound the minimum uniformly in $r$ by
\[
 \min\left\{\frac{x}{\beta^2},\frac{Mr}{x^2\beta},
                              \frac{x}{r^{2/3}}\right\}
 \le
 \min\left\{\frac{x}{\beta^2},
            \frac{M^{2/5}}{x^{1/5}\beta^{2/5}}\right\}.
\]
Indeed, the weighted geometric mean of the last two terms on the
left with weights $2/5$ and $3/5$ eliminates $r$. The two terms
on the right agree at $Y=(M\beta^4)^{1/3}$. There are $O(n/x)$
blocks per class. Summing the increasing term up to $Y$ and the
decreasing term thereafter gives total time
\[
 O\left(M+n\left(\log M+\frac X\beta+
                      \frac M{X^2}+\frac Y{\beta^2}\right)\right)
   =O\left(M+\frac{nM^{1/3}}{\log^{2/3} M}\right).
\]
This includes the preprocessing and the reconstruction of
Section~\ref{sec:simple}.
\clearpage
\endgroup
\begingroup
\linespread{0.97}\selectfont
\setlength{\abovedisplayskip}{5pt plus 2pt minus 2pt}
\setlength{\belowdisplayskip}{5pt plus 2pt minus 2pt}
\section{An alternative algorithm using jump queries}\label{app:jump}

Combining the short-word test of Appendix~\ref{app:masks} with the
jump queries of Bringmann et al.~\cite{BGL} also gives a deterministic
$O(M+nM^{1/3})$-time algorithm without matrix multiplication.
Here we use Boolean convolution for the long words. Bringmann et
al.~\cite[Section~4.2 of the full version]{BGL} reduce this operation
to fast integer multiplication.

Let $\beta$ be as in Appendix~\ref{app:log}.
Let $T$ be the smallest power of two at least $M^{1/3}\beta$.
We intersect all ranges of boundaries with $[0,n]$.

\begin{fact}[{\cite[Lemma 2 of the full version]{BGL}}]\label{fact:jump}
After $O(M+n\log M)$-time preprocessing, given a class $D_x$,
a boundary $b$, and a subset $U$ of $\ints{b-2x+1}{b}$, we can report
all $j\in\ints{b+1}{b+2x}$ such that $\txt{i}{j}\in D_x$ for some
$i\in U$ in $O(\sqrt{xM\beta})$ time.
\end{fact}

For each $x\ge T$, we partition the starting boundaries $0,\ldots,n-1$
into blocks of $x$ consecutive boundaries. As soon as we know all
bits of a full block ending at $b$, we make a jump query at $b$
with the reachable boundaries of this block as $U$ and mark every
reported boundary. Each word in $D_x$ starting in this block ends strictly
after $b$ and at most $2x$ positions beyond it. No such word can
start in a final incomplete block.

\paragraph{Combining the two tests.}
Initially $P[0]=1$ and only bit 1 of $R_1$ is set.
We process the boundaries $j=1,\ldots,n$ in this order.
We set $P[j]=1$ iff $j$ is marked or the short-word test succeeds.
We then form $R_{j+1}$ and process the full blocks ending at $j$.
Indeed, the starting block of every long word ending at $j$ has
already been processed. Hence, by induction, $j$ is marked iff
some such word starts at a reachable boundary. The bitwise test
accounts for the short words.

Forming and reading a query takes $O(x)$ time, covered by
Fact~\ref{fact:jump}. Summing over powers of two, the total time is
\begin{align*}
 O\left(M+n\log M+\frac{nT}{\beta}
       +\sum_{x\ge T}\frac n x\sqrt{xM\beta}\right)
 &=O\left(M+n\log M+n\left(\frac T\beta+
                       \sqrt{\frac{M\beta}{T}}\right)\right)\\
 &=O(M+nM^{1/3}).
\end{align*}

\subsection{Jump queries over integer alphabets}

We prove Fact~\ref{fact:jump} following Bringmann et al.~\cite[Section~4.2]{BGL}.
Selecting trie nodes by subtree terminal counts allows the paths
to share an initial part.

For a fixed nonempty $D_x$ we construct the trie of the reversed
words in $D_x$. For each ending boundary $j$ we obtain the deepest
node $z_j$ reached by the reversed prefix $S(0,j]$ using
Appendix~\ref{app:strings}. A word of length $d$ in this class ends
at $j$ iff the path to $z_j$ contains a terminal of depth $d$.

Let $\lambda=\ceil{\sqrt{M\beta/x}}$, where $\beta$ is as in
Appendix~\ref{app:log}. We process the trie from the leaves to
the root. At a node $v$ we sum the counts passed up by its children
and add one if $v$ is terminal. If the sum is at least $\lambda$,
we select $v$ and pass up zero. Otherwise we pass up the sum.
Each selection accounts for at least $\lambda$ distinct terminals
that are never counted again. There are at most
$|D_x|/\lambda\le M/(x\lambda)$ selected nodes.

For any node $z$, let $w$ be its deepest selected ancestor, allowing
$w=z$. The part of the path strictly below $w$ contains fewer
than $\lambda$ terminals. Indeed, if $w\ne z$, all these terminals
contribute to the count passed up by the child of $w$ on the
path. If there is no selected ancestor, the entire path contains
fewer than $\lambda$ terminals, by the count at the root. We store
the deepest selected ancestor of each node, if any, in one traversal.

For a query $(x,b,U)$ as in Fact~\ref{fact:jump}, we form the
polynomial in an indeterminate $Y$ given by
\[
   F_U(Y)=\sum_{i\in U}Y^{i-b+2x-1}.
\]
For every selected node $w$ we compute the support of $F_U(Y)Q_w(Y)$, where
\[
   Q_w(Y)=\sum_{\substack{v\ \mathrm{terminal\ on\ the\ path}\\
                           \mathrm{from\ the\ root\ to}\ w}}
                          Y^{\operatorname{depth}(v)}.
\]
We can form $Q_w$ by walking up the path in $O(x)$ time per
selected node. The support, i.e., the set of exponents with nonzero
coefficients, is the sumset of two sets of integers in $[0,2x)$.
Boolean convolution computes it in
$O(x\log(2x))=O(x\beta)$ time as in~\cite[Section~4.2 of the full
version]{BGL}.

For each $b<j\le\min(n,b+2x)$ we consider the path to $z_j$.
We use the terminal ancestor pointers to test the fewer than
$\lambda$ terminals below the deepest selected ancestor of $z_j$,
or all terminals if there is none. At a terminal of depth $d$ we test
whether $j-d\in U$. If a deepest selected ancestor $w$ exists,
the coefficient of $Y^{j-b+2x-1}$ in $F_U(Y)Q_w(Y)$ counts exactly
the remaining matches. In particular a terminal at $w$ is included
in the product. We report $j$ if either test succeeds.

The preprocessing takes $O(M+n\log M)$ time over all classes.
The time per query is
$O(x\lambda+M\beta/\lambda)=O(\sqrt{xM\beta})$.

\paragraph{Example.}
Let $D=D_4=\{\str{a}^4,\str{a}^5,\str{a}^6,\str{a}^7\}$ and
$S=\str{a}^8$. We have $M=22$ and $\lambda=3$. In the reversed
trie, the terminals of depths 7, 6, and 5 cause the node $w$ of
depth 5 to be selected. Its count is then reset to zero.
The terminal of depth 4 lies on the path to $w$.

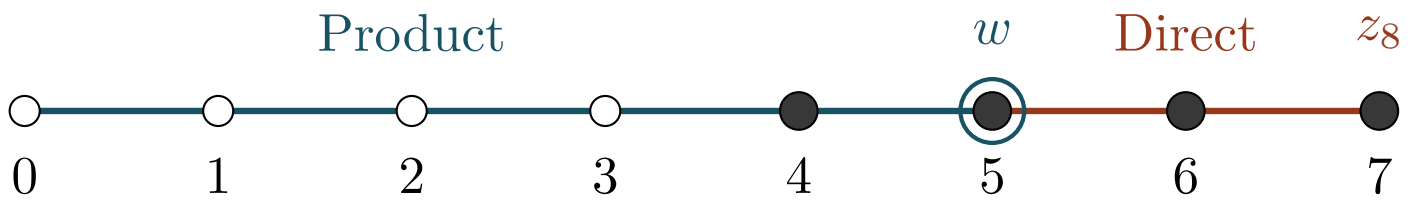
\begin{center}
\begin{tikzpicture}[x=1.28cm,y=.65cm,font=\small,>=Stealth]
\draw[teal,very thick] (0,0)--(5,0);
\draw[clay,very thick] (5,0)--(7,0);
\foreach \i in {0,...,7}{
  \ifnum\i<4
    \node[circle,fill=white,draw,inner sep=2pt] at (\i,0){};
  \else
    \node[circle,draw,fill=black!78,inner sep=2.5pt] at (\i,0){};
  \fi
  \node at (\i,-.66){$\i$};}
\draw[teal,thick] (5,0) circle[radius=6pt];
\node[teal] at (5,.8){$w$};
\node[clay] at (7,.8){$z_8$};
\node[teal] at (2,.8){Product};
\node[clay] at (6,.8){Direct};
\end{tikzpicture}
\end{center}

Let $b=5$ and $U=\{2,3,4\}$. At $j=8$ the coefficient of
$Y^{10}$ in
\[
    (Y^4+Y^5+Y^6)(Y^4+Y^5)
\]
is 2, accounting for the words of lengths 4 and 5 starting at
boundaries 4 and 3. Of the two longer words, only the one of
length 6 starts at a boundary in $U$. The two tests together
therefore account for all three starting boundaries.
\clearpage
\endgroup
\end{document}